\documentclass[10pt,twocolumn,journal]{IEEEtran}
\usepackage{latexsym}
\usepackage{float}
\usepackage{amsfonts}
\usepackage{amsbsy}
\usepackage{amssymb}
\usepackage{times}
\usepackage{graphicx}
\usepackage{setspace}
\usepackage{enumerate}
\usepackage[usenames]{color}
\usepackage{epstopdf}
\usepackage{cite}
\usepackage{amssymb}
\usepackage{amsfonts}
\usepackage{graphicx}
\usepackage{epsfig}
\usepackage{psfrag}
\usepackage{xcolor}
\usepackage{amsfonts, bm}
\usepackage{epstopdf}
\usepackage{cite}
\usepackage{color}
\usepackage{xcolor}
\usepackage{verbatim}
\usepackage{multirow}
\usepackage{array}
\usepackage{booktabs}
\usepackage{amsthm}
\usepackage{makecell}
\usepackage{units}
\usepackage[linesnumbered, ruled]{algorithm2e}
\usepackage{algpseudocode}
\usepackage[ruled]{algorithm2e}
\usepackage{amsmath}
\usepackage{xurl}
\usepackage[colorlinks=true, linkcolor=black, citecolor=black, urlcolor=black]{hyperref}
\usepackage{subcaption}
\IEEEoverridecommandlockouts
\begin{document}
\title{Learning Dynamic Channel Knowledge Maps with Real-Time Rendering and Uncertainty Awareness}
\author{\IEEEauthorblockN{Kequan Zhou, Guangyi Zhang, Hanlei Li, Yunlong Cai, and Guanding Yu}
	\thanks{ K. Zhou, G. Zhang, H. Li, Y. Cai, and G. Yu are with the College of Information Science and Electronic Engineering, Zhejiang University, Hangzhou 310027, China (e-mail: kqzhou@zju.edu.cn; zhangguangyi@zju.edu.cn; hanleili@zju.edu.cn; ylcai@zju.edu.cn; yuguanding@zju.edu.cn).
	}
}

\maketitle
\vspace{-3.3em}
\begin{abstract}
Most channel knowledge map (CKM) approaches are developed for quasi-static propagation environments and may lose prediction accuracy when the environment changes.
Adapting these maps often requires costly online calibration or residual downlink pilots.
In this paper, we propose Dynamic Radiance Field Transformation (DRAFT) for real-time CKM inference in multiple-input multiple-output (MIMO) systems under dynamic propagation conditions.
DRAFT uses radio-frequency (RF) radiance fields to predict full downlink channel state information (CSI) from routinely acquired uplink CSI, without requiring online calibration or downlink pilots.
To model dynamic propagation environments, DRAFT generates radiance-field parameters from the current input, allowing the field to reflect instantaneous propagation conditions.
Moreover, DRAFT combines lightweight field rendering with post-render antenna-domain unfolding to reduce computational cost and enable real-time inference.
A regional expert strategy is further designed to support large-area deployment by activating only one compact expert model for each input, keeping inference latency low.
Additionally, we analyze channel prediction uncertainty and further develop a multi-hypothesis radiance-field mechanism, using disagreement among candidate CSI predictions as an online reliability metric.
Experiments on simulated and measured channels demonstrate improved CSI fidelity, faster training, and lower inference latency than representative baselines.
Moreover, DRAFT effectively distinguishes low- and high-risk predictions.
\end{abstract}

\IEEEpeerreviewmaketitle

\section{Introduction}\label{intro}

Emerging applications in future 6G networks are driving the deployment of massive multiple-input multiple-output (MIMO) systems and ultra-wideband communications, imposing increasingly stringent requirements on timely and accurate channel state information (CSI) acquisition \cite{Wang2021a,Lu2022communicating,You2025next,Zhao2025energy,Zhou2025feature}.
However, conventional pilot-based channel estimation and CSI feedback incur substantial overhead in MIMO systems employing orthogonal frequency-division multiplexing (OFDM), especially as the numbers of antennas and subcarriers increase \cite{Wu2024transformer,Zhang2024scan,Chen2023viewing}.
Channel knowledge map (CKM) has therefore emerged as a promising environment-aware paradigm that exploits the inherent relationship between wireless channels and the surrounding environment to provide a compact representation of channel variations and enable low-overhead CSI acquisition \cite{Zeng2024a,Liu2025channel,Wang2026toward}.
Nevertheless, constructing accurate and efficient CKMs remains challenging in complex and dynamic wireless environments \cite{Jiang2026dynamic}.

\subsection{Prior Work}

Existing CKM construction methods have evolved from conventional model-based and model-free approaches toward hybrid frameworks that integrate wireless propagation knowledge with data-driven learning \cite{Xie2024on}.
Model-based methods exploit explicit channel models or propagation mechanisms, offering favorable interpretability and data efficiency, whereas their accuracy can be limited by simplified assumptions in complex radio environments \cite{Karttunen2017spatially,Kanhere2023calibration,Li2022channel}.
In contrast, model-free methods learn channel characteristics directly from collected data using deep neural networks (DNNs), providing stronger representation capability at the cost of increased data dependence \cite{Liu2021fire,Jin2025an,Sifaou2025semi}.
Hybrid methods integrate propagation knowledge with data-driven learning, with representative directions including neural ray tracing \cite{Orekondy2023winert,Jin2025sandwich,Hoydis2024learning} and radio-frequency (RF) radiance field modeling \cite{Wu2024embracing,Zhao2023nerf2,Yang2026gsrf,Wen2025wrf}.
In \cite{Hoydis2024learning}, differentiable ray tracing was combined with trainable material parameters that retain explicit physical interpretations.
NeRF$^2$ \cite{Zhao2023nerf2} adapted neural radiance fields to uplink-to-downlink CSI inference.
More recently, three-dimensional Gaussian splatting (3DGS) was employed for efficient RF data synthesis and wireless channel prediction \cite{Yang2026gsrf,Wen2025wrf}.

According to the dimensionality of the stored channel knowledge, CKMs can be categorized as scalar-valued, vector-valued, and tensor-valued \cite{Wang2026toward}.
Scalar-valued CKMs describe the radio environment through individual channel quantities or indices, such as path loss, received signal strength (RSS), and beam index \cite{Chen2024diffraction,Wu2021environment,Wang2026beamckm}.
For multi-antenna systems, BeamCKM \cite{Wang2026beamckm} constructed beam-dependent path-loss maps conditioned on transmit and receive beam indices.
Vector-valued CKMs retain richer multipath information, including multipath components (MPCs), channel impulse response (CIR), and power angular spectra (PASs) \cite{Bian2025genert,Bian2026p,Wen2026point2radio}.
In this category, GeNeRT \cite{Bian2025genert} predicted MPCs through physics-informed neural ray tracing, whereas the authors in \cite{Wen2026point2radio} jointly reconstructed path-gain and PAS maps.
Tensor-valued CKMs target complete complex CSI across antennas and subcarriers \cite{Zhou2026f4,Chen2025channel}.
Along this direction, F$^4$-CKM \cite{Zhou2026f4} reconstructed full MIMO-OFDM CSI through RF radiance field rendering, while the framework in \cite{Chen2025channel} recovered current channels from outdated samples and coarse estimates.

The input information adopted for channel inference provides another perspective for categorizing existing CKM approaches.
Location-based methods follow the conventional CKM paradigm, with user locations serving as the primary queries for channel retrieval or inference \cite{Wu2025ckmimagenet}.
Location-assisted approaches augment location information with complementary observations to improve representation capability and robustness.
Specifically, NeWRF \cite{Lu2024newrf} combined user locations with estimated angle-of-arrival (AoA) information for CSI reconstruction, while the multi-modal framework in \cite{Zhao2026adaptive} integrated location information with heterogeneous sensing observations for robust beam prediction.
However, location-based reconstruction of complex CSI can require user locations with wavelength-level accuracy and may also raise privacy concerns.
Location-agnostic approaches therefore infer channel knowledge directly from readily available wireless observations.
FIRE \cite{Liu2021fire} and NeRF$^2$ \cite{Zhao2023nerf2} predicted downlink CSI from uplink observations using model-free and RF radiance field modeling methods, respectively, while F$^4$-CKM \cite{Zhou2026f4} extended this paradigm to full MIMO-OFDM CSI by exploiting spatial-frequency channel correlations.

Despite these advances, most CKM methods have been developed under quasi-static settings, where the radio environment is assumed to remain nearly unchanged during map construction and inference \cite{Shen2025nerf,Chen2026ckm,Li2026u6g,Zhao2025frequency}.
In practice, moving objects and environmental variations continuously alter propagation conditions, potentially rendering a pre-constructed CKM outdated.
One line of research therefore focuses on rapid CKM updating or reconstruction \cite{Wang2025update,Chen2026construction,Zeng2026sparse,Li2026voxel}.
Among these works, the compact voxelized RF representation in \cite{Li2026voxel} enabled fast few-shot CKM construction under environmental changes.
A complementary line of research explicitly models instantaneous channel variations.
The framework in \cite{Wu2024environment} combined CKM with dynamic sensing information, while WRF-GS+ \cite{Wen2026wrf} introduced deformable 3D Gaussians to enhance model adaptability.
LAD-CKM \cite{Zhou2026location} further exploited instantaneous uplink CSI and partial downlink CSI to adapt RF radiance field queries to current channel conditions.

\subsection{Motivation and Contributions}\label{Motivation}
Despite recent advances, CKM-based CSI acquisition in dynamic environments still faces three key limitations:

\begin{itemize}
	
	\item \textit{Additional online overhead:}
	Existing CKM approaches often require online calibration or residual downlink pilots to maintain accurate CSI estimation in dynamic environments.
	These requirements introduce additional online overhead, limiting the reduction in channel acquisition cost offered by CKMs.
	
	\item \textit{Lack of efficient dynamic representation:}
	High-fidelity dynamic CKMs require expressive models to capture time-varying propagation characteristics, but such models introduce substantial computational overhead.
	Meanwhile, lightweight models typically sacrifice representation capability, leading to a fundamental trade-off between dynamic modeling accuracy and real-time inference efficiency.
	
	\item \textit{Lack of uncertainty characterization:}
	In dynamic environments, moving scatterers can block propagation paths or introduce new reflections, making it difficult to ensure the reliability of individual CKM predictions.
	Identifying potentially unreliable predictions is therefore important, yet existing methods mainly focus on channel reconstruction with limited assessment of prediction reliability.
\end{itemize}

In this paper, we propose a \textbf{D}ynamic \textbf{Ra}diance \textbf{F}ield \textbf{T}ransformation (DRAFT) framework for real-time channel knowledge mapping in dynamic wireless environments.
To address the first limitation, DRAFT uses the current uplink CSI as its sole online wireless observation, without requiring online calibration or downlink pilot transmission.
This design is motivated by three considerations.
First, uplink CSI is routinely acquired in practical systems and is therefore readily available.
Second, its high dimensionality provides an informative observation of the instantaneous propagation condition.
Third, uplink and downlink transmissions experience the same physical environment, linking the observed uplink channel to the corresponding downlink characteristics.
Based on these considerations, DRAFT establishes an end-to-end uplink-to-downlink CKM inference framework.
Specifically, we extend conventional RF radiance field modeling \cite{Zhou2026f4} to dynamic environments, where the uplink CSI serves both as a wireless observation that adapts the field to the current propagation state and as the query for field rendering.

To address the second limitation, we develop a hierarchical architecture that combines expressive field transformation with lightweight rendering.
To model dynamic propagation, we design a hypernetwork, termed DrafterNet, which generates field parameters from the current uplink CSI observation.
These parameters serve directly as the weights and biases of field networks, transforming the field online to reflect instantaneous propagation conditions.
The resulting field is then queried through the standard RF radiance field rendering procedure, which repeatedly invokes field networks at virtual radiators.
While existing methods can represent complex MIMO wireless channels, they typically produce a full antenna-domain response at each field-network invocation, incurring significant additional computational cost \cite{Zhao2023nerf2,Zhou2026f4}.
Unlike these methods, we render scalar responses and integrate them along each ray before reconstructing the full MIMO CSI through spatial unfolding, avoiding repeated antenna-domain computation.
A lightweight refiner then uses local and global context to correct residual mismatch.
We further propose a regional expert strategy that activates only one compact expert model for each input, enabling large-area deployment with low inference cost.

To address the third limitation, we formulate dynamic CKM inference from a conditional uncertainty perspective and characterize its prediction reliability.
The uplink CSI observation may not uniquely distinguish dynamic propagation states that correspond to different downlink channels, leaving ambiguity about which channel to predict.
Consequently, a single deterministic CSI prediction cannot explicitly represent these alternative channel realizations.
DRAFT therefore constructs a multi-hypothesis representation by generating and weighting multiple candidate radiance fields for downlink CSI prediction.
Moreover, the degree of ambiguity varies across inputs, resulting in heterogeneous prediction difficulty that cannot be captured by a single deterministic output.
To quantify this uncertainty, we design a target-free metric based on candidate disagreement to enable online reliability assessment and identify high-risk predictions.

In summary, the key contributions of this paper are as follows:

\begin{itemize}
	
	\item We propose DRAFT, a dynamic CKM framework that uses current uplink CSI as the sole online channel observation for real-time downlink CSI prediction.
	DRAFT predicts full MIMO-OFDM downlink CSI without relying on online calibration or downlink pilots.
	A regional expert strategy is further proposed to enable large-area deployment by activating only one compact expert model per input.
	
	\item We develop a hierarchical radiance field transformation architecture that combines expressive one-shot field transformation with lightweight dense rendering.
	We further design a post-render MIMO spatial unfolding scheme with lightweight antenna-domain refinement to reduce inference overhead while preserving CSI reconstruction fidelity.
	
	\item We analyze prediction uncertainty in dynamic CKM inference and develop a multi-hypothesis radiance-field framework to characterize such ambiguity.
	We then propose a candidate disagreement metric for online reliability assessment and identification of high-risk predictions.
	
	\item Extensive experiments are conducted on both simulated and measured channel datasets against representative CKM baselines.
	The results demonstrate improved CSI prediction accuracy and inference efficiency, while confirming that DRAFT effectively distinguishes between low- and high-risk predictions.
	
\end{itemize}

\subsection{Organization and Notation}
The remainder of the paper is organized as follows.
Section \ref{systemModel} describes the system model of dynamic CKM based on RF radiance field techniques.
The detailed designs of DRAFT are presented in Section \ref{methods}.
Then, simulation results are provided in Section \ref{Simulation}, and Section \ref{Conclusion} concludes the paper.

Unless otherwise specified, scalars, vectors, and tensors of dimension greater than one are denoted by lowercase, boldface lowercase, and boldface uppercase letters, respectively.
For vectors and tensors, $(\cdot)^{\mathsf T}$, $(\cdot)^{\mathsf H}$, and $||\cdot||$ denote their transpose, conjugate transpose, and Euclidean norm, respectively.
Finally, $\mathbb{C}^{m\times n}(\mathbb{R}^{m\times n})$ is the space of $m\times n$ complex (real) matrices.

\section{Dynamic CKM Modeling}\label{systemModel}

In this section, we first define dynamic CKM for the considered system and then develop a dynamic RF radiance field model to characterize the underlying time-varying wireless propagation.

\subsection{Definition of Dynamic CKM}\label{dckm}

We consider a frequency-division duplex (FDD) MIMO-OFDM system, where the base station (BS) is equipped with $N_t$ antennas, the user equipment (UE) has $N_r$ antennas, and both uplink and downlink transmissions span $N_c$ OFDM subcarriers.
Let $t$ denote the coherence-block index and $\mathbf{p}_t\in\mathbb{R}^{3}$ denote the corresponding UE location.
The uplink and downlink CSI tensors associated with the UE at $\mathbf{p}_t$ are denoted by
\begin{IEEEeqnarray}{rCl}
	\mathbf{H}^{\mathrm{U}}_t,\mathbf{H}^{\mathrm{D}}_t
	&\in&
	\mathbb{C}^{N_c\times N_r\times N_t},
\end{IEEEeqnarray}
respectively.

Conventional CKMs infer channel knowledge from the UE location $\mathbf{p}_t$.
However, obtaining accurate user locations is challenging, while their disclosure may also raise privacy concerns.
We therefore consider a broader formulation in which an observation $\mathbf{Y}_t(\mathbf{p}_t)$ associated with the UE at $\mathbf{p}_t$ is mapped to the corresponding channel knowledge.
In this work, we adopt the uplink CSI estimate, which is routinely available at the BS, as this observation, given by
\begin{IEEEeqnarray}{rCl}
	\mathbf{Y}_t(\mathbf{p}_t)
	&\triangleq&
	\widehat{\mathbf{H}}^{\mathrm{U}}_t
	=
	\mathbf{H}^{\mathrm{U}}_t+\mathbf{N}_t,
	\label{uplinkObservation}
\end{IEEEeqnarray}
where $\mathbf{N}_t$ denotes the uplink channel estimation error.
We use $\mathbf{Y}_t$ as the online query without requiring accurate user locations as inputs\footnote{Unless otherwise specified, $\mathbf{Y}_t$ hereafter denotes $\mathbf{Y}_t(\mathbf{p}_t)$.}.

At an abstract level, a dynamic CKM maps the current wireless observation and propagation environment to the desired channel knowledge.
Let $\mathbf{E}_t$ represent the non-frequency factors governing the channels within coherence block $t$, including the static scene, the instantaneous states of moving scatterers, and the physical link configuration.
Let the uplink and downlink frequency vectors be $\mathbf{f}^{\mathrm{U}}=[f^{\mathrm{U}}_1,\ldots,f^{\mathrm{U}}_{N_c}]^{\mathsf T}$ and $\mathbf{f}^{\mathrm{D}}=[f^{\mathrm{D}}_1,\ldots,f^{\mathrm{D}}_{N_c}]^{\mathsf T}$, respectively.
The dynamic CKM mapping can then be expressed as
\begin{IEEEeqnarray}{rCl}
	\mathbf{H}^{\mathrm{D}}_t
	&=&
	\mathcal{P}\bigl(\mathbf{Y}_t,\mathbf{E}_t;\mathbf{f}^{\mathrm{U}},\mathbf{f}^{\mathrm{D}}\bigr),
	\label{dynamicChannel}
\end{IEEEeqnarray}
where $\mathcal{P}(\cdot)$ denotes the channel-knowledge mapping for the specified frequency bands.
Although the uplink and downlink channels operate at different frequencies, their shared propagation environment $\mathbf{E}_t$ induces correlation between their channel responses.

Since $\mathbf{E}_t$ is generally unavailable during online communication, an implicit representation can instead be constructed from historical channel pairs and the current uplink observation $\mathbf{Y}_t$.
Let
\begin{IEEEeqnarray}{rCl}
	\mathcal{D}
	&\triangleq&
	\left\{\bigl(\mathbf{Y}_{\ell},\mathbf{H}^{\mathrm{D}}_{\ell}\bigr)\right\}_{\ell=1}^{N_{\mathrm{tr}}}
	\label{historicalDataset}
\end{IEEEeqnarray}
denote the $N_{\mathrm{tr}}$ historical channel pairs collected across different UE locations and propagation states for CKM construction.
The resulting environment representation $\widehat{\mathbf{E}}_t$ is expressed as
\begin{IEEEeqnarray}{rCl}
	\widehat{\mathbf{E}}_t
	&=&
	\mathcal{A}\bigl(\mathbf{Y}_t;\mathcal{D}\bigr),
	\label{environmentConstruction}
\end{IEEEeqnarray}
where $\mathcal{A}(\cdot;\cdot)$ denotes the environment-construction mapping.
Unlike a quasi-static CKM with a fixed environment representation, $\widehat{\mathbf{E}}_t$ depends on the current observation to account for instantaneous environmental variations.

Substituting (\ref{environmentConstruction}) into (\ref{dynamicChannel}) yields the constructed dynamic CKM:
\begin{IEEEeqnarray}{rCl}
	\widehat{\mathbf{H}}^{\mathrm{D}}_t &=& \mathcal{P}\Bigl(\mathbf{Y}_t,\mathcal{A}\bigl(\mathbf{Y}_t;\mathcal{D}\bigr);\mathbf{f}^{\mathrm{U}},\mathbf{f}^{\mathrm{D}}\Bigr) \IEEEyesnumber\IEEEyessubnumber\label{dynamicCKMComposition}\\
	&\triangleq& \mathcal{C}\bigl(\mathbf{Y}_t;\mathcal{D}\bigr), \IEEEyessubnumber\label{dynamicCKMDefinition}
\end{IEEEeqnarray}
where $\mathcal{C}(\cdot;\cdot)$ denotes the composite CKM mapping formed by $\mathcal{P}(\cdot)$ and $\mathcal{A}(\cdot;\cdot)$.
For fixed uplink and downlink frequency vectors, a parameterized implementation can be written as $\mathcal{C}_{\bm{\vartheta}}(\mathbf{Y}_t)$.
Here, $\bm{\vartheta}$ denotes the trainable parameters learned offline from $\mathcal{D}$, while $\mathbf{Y}_t$ conditions the mapping on the current propagation environment.

\subsection{Dynamic RF Radiance Field}\label{radianceField}

To provide a concrete realization of the dynamic CKM mapping
$\mathcal{C}\bigl(\mathbf{Y}_t;\mathcal{D}\bigr)$
in (\ref{dynamicCKMDefinition}), we extend conventional RF radiance field modeling
\cite{Zhao2023nerf2,Lu2024newrf,Zhou2026f4}
to dynamic environments.
Specifically, the persistent parameters $\bm{\vartheta}$ learned from
$\mathcal{D}$ specify a transformation from the current uplink observation
$\mathbf{Y}_t$ to the field parameters $\bm{\Theta}_t$ for coherence block $t$.
The corresponding RF radiance field is represented by the continuous function
$\mathcal{G}_{\bm{\Theta}_t}(\cdot)$.

\subsubsection{Basic Formulation}\label{basicField}

For clarity, we first consider a single-antenna single-carrier system operating at carrier frequency $f$.
According to the Huygens-Fresnel principle, when an RF signal reaches a volume element through multiple propagation paths, the element can be regarded as a secondary source that re-radiates the aggregated incident signal \cite{Zhao2023nerf2}.

Based on this principle, the propagation domain is discretized by tracing a set of sampling rays $\{\bm{\omega}_i\}_{i=1}^{N_a}$ from the receiving antenna, where $N_a$ denotes the number of angular directions.
Along the $i$-th ray, $N_s$ virtual radiators are placed at radial distances $\{d_{ij}\}_{j=1}^{N_s}$, where $d_{ij}$ denotes the distance from the receiving antenna to the $j$-th radiator.
Each radiator represents a radial interval of length $\delta_{ij}$, defined as
\begin{IEEEeqnarray}{rCl}
	\delta_{ij}
	&\triangleq&
	\begin{cases}
		d_{i,j+1}-d_{ij}, & 1\leq j<N_s,\\
		d_{i,N_s}-d_{i,N_s-1}, & j=N_s.
	\end{cases}
	\label{radialInterval}
\end{IEEEeqnarray}
The ray directions and radial distances are defined relative to the receiving antenna and do not require explicit user or scatterer coordinates.

\begin{figure}[t]
	\centering
	\includegraphics[width=0.35\textwidth]{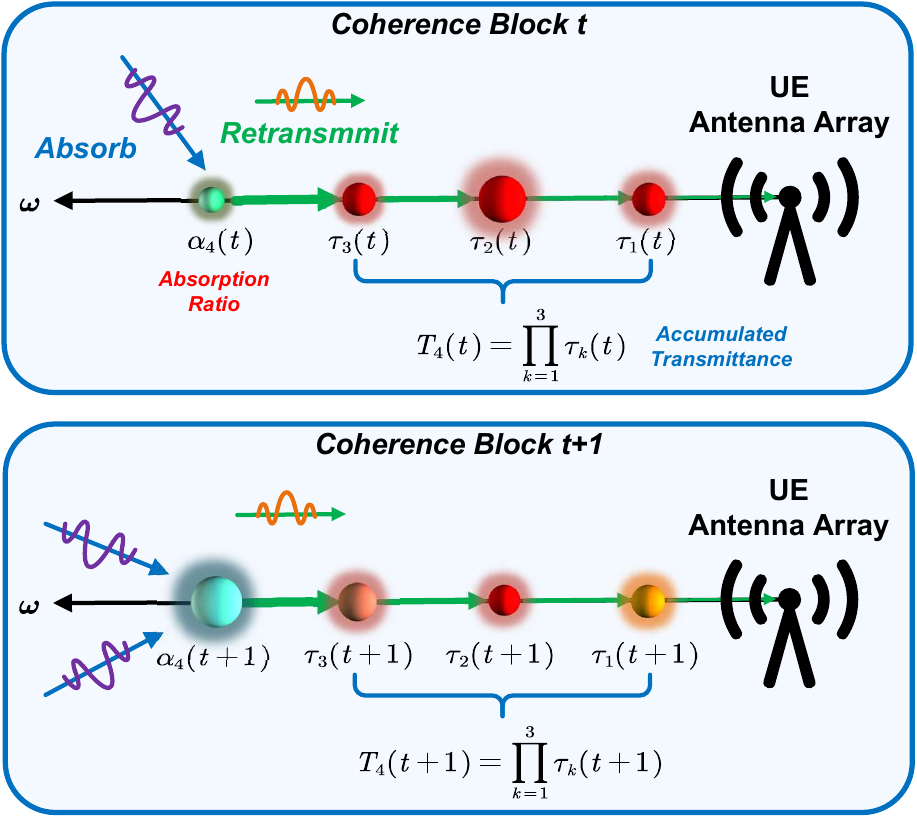}
	\captionsetup{font=footnotesize}
	\caption{Propagation modeling for the dynamic RF radiance field.}
	\label{synthesize}
\end{figure}

Let $\mathbf{q}(t)\in\mathbb{R}^{D_q}$ denote a field query derived from the current uplink observation $\mathbf{Y}_t$, where $D_q$ denotes the query dimension for a single carrier.
Each virtual radiator is characterized by a complex aggregation coefficient $\gamma_{ij}(t)$ and a nonnegative interaction strength $\sigma_{ij}(t)$.
The dynamic RF radiance field is then expressed as
\begin{IEEEeqnarray}{rCl}
	\mathcal{G}_{\bm{\Theta}_t}(\cdot):
	\bigl(\mathbf{q}(t),\bm{\omega}_i,d_{ij}\bigr)
	&\longmapsto&
	\bigl(\gamma_{ij}(t),\sigma_{ij}(t)\bigr).
	\label{basicFieldMapping}
\end{IEEEeqnarray}
If $x(t)$ denotes the signal transmitted by the BS and $s_{ij}(t)$ denotes the signal re-radiated by the corresponding virtual radiator, the aggregation coefficient is given by
$\gamma_{ij}(t)=s_{ij}(t)/x(t)$.
The quantity $\sigma_{ij}(t)$ is treated as a learned effective interaction strength rather than a directly measured material parameter.

Over the radial interval $\delta_{ij}$ represented by the $j$-th radiator, the interaction strength determines the absorption ratio
\begin{IEEEeqnarray}{rCl}
	\alpha_{ij}(t)
	&=&
	1-\exp\bigl(-\sigma_{ij}(t)\delta_{ij}\bigr),
	\label{dynamicAlpha}
\end{IEEEeqnarray}
which represents the fraction of the incident contribution absorbed and re-radiated by the virtual radiator.
Let $\tau_{ij}(t)=1-\alpha_{ij}(t)$ denote the transmittance of the individual radiator.
The accumulated transmittance before the $j$-th radiator along the $i$-th ray is therefore
\begin{IEEEeqnarray}{rCl}
	T_{ij}(t)
	&=&
	\prod_{k=1}^{j-1}\tau_{ik}(t)
	=
	\prod_{k=1}^{j-1}
	\bigl(1-\alpha_{ik}(t)\bigr),
	\label{dynamicTransmittance}
\end{IEEEeqnarray}
where $k$ indexes the radiators preceding the $j$-th radiator and $T_{i1}(t)=1$.

The propagation from each virtual radiator to the receiving antenna is further characterized by the free-space propagation loss, given by
\begin{IEEEeqnarray}{rCl}
	A(f,d_{ij})
	&=&
	\frac{c_0}{4\pi f d_{ij}},\,\,
	\Phi(f,d_{ij})
	=
	\exp\!\left(-\mathrm{j}\frac{2\pi f d_{ij}}{c_0}\right),
	\label{freeSpaceFactors}
\end{IEEEeqnarray}
where $c_0$ denotes the speed of light.
Integrating the contributions of all virtual radiators, the rendered downlink channel coefficient is given by
\begin{IEEEeqnarray}{rCl}
	\widehat{h}^{\mathrm{D}}(f,t)
	&=&
	\sum_{i=1}^{N_a}\sum_{j=1}^{N_s}
	T_{ij}(t)\alpha_{ij}(t)
	A(f,d_{ij})\Phi(f,d_{ij})\gamma_{ij}(t).
	\IEEEeqnarraynumspace
	\label{basicFieldChannel}
\end{IEEEeqnarray}

The propagation process characterized by (\ref{dynamicAlpha})-(\ref{basicFieldChannel}) is illustrated in Fig.~\ref{synthesize}.
Unlike a static RF radiance field with one fixed parameter set across coherence blocks, the dynamic formulation conditions $\bm{\Theta}_t$ on the current uplink observation $\mathbf{Y}_t$, allowing the interaction strengths and aggregation coefficients to adapt to each coherence block.

\begin{figure*}[t]
	\centering
	\includegraphics[width=0.85\textwidth]{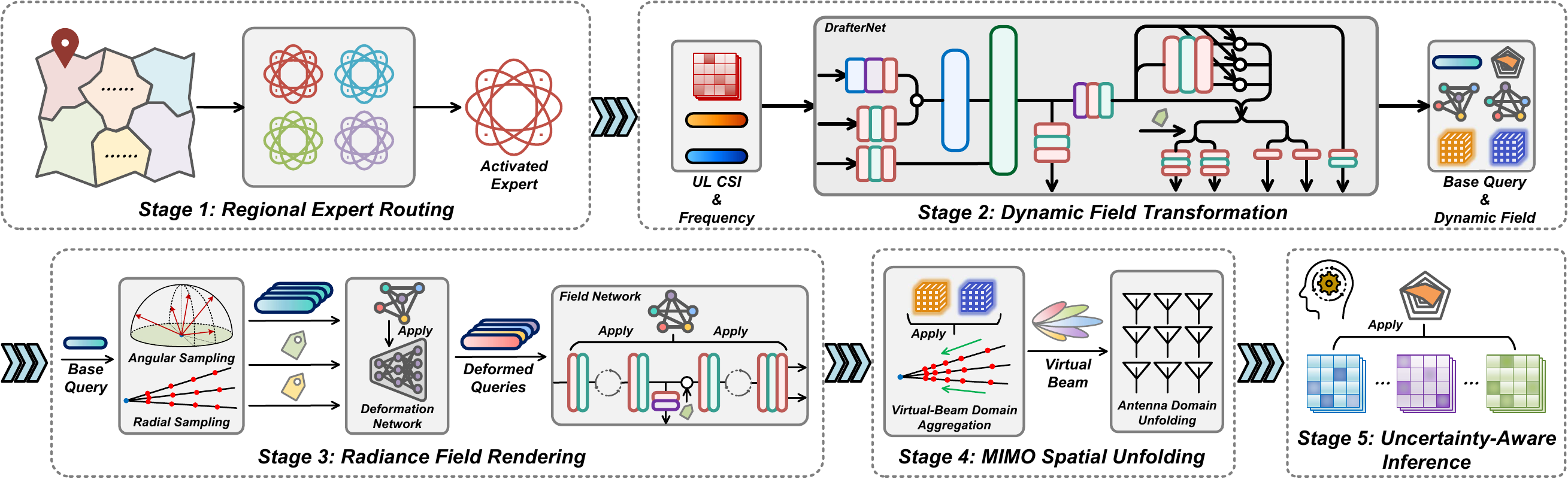}
	\captionsetup{font=footnotesize}
	\caption{The construction pipeline of DRAFT.
		After regional expert selection, DrafterNet uses the uplink CSI and subcarrier frequencies to generate field parameters, a base query, and virtual-beam coefficients.
		Following virtual radiator sampling, the base query is deformed for each radiator and fed into the candidate fields to predict interaction strengths and complex aggregation coefficients.
		Virtual-beam aggregation and antenna-domain unfolding then produce candidate downlink CSI predictions.
		Finally, these predictions are fused using learned weights, while their disagreement provides an online uncertainty score.}
	\label{pipeline}
\end{figure*}

\subsubsection{MIMO-OFDM Extension}\label{extendField}

We next extend the basic formulation to the MIMO-OFDM setting.
For OFDM transmission, the $D_q$-dimensional field query is expanded to $\mathbf{q}(t)\in\mathbb{R}^{N_cD_q}$ to jointly represent the $N_c$ target downlink subcarriers.
Let $\bm{\gamma}_{ij}(t)=[\gamma_{ij1}(t),\ldots,\gamma_{ijN_c}(t)]^{\mathsf T}\in\mathbb{C}^{N_c}$ and $\bm{\sigma}_{ij}(t)=[\sigma_{ij1}(t),\ldots,\sigma_{ijN_c}(t)]^{\mathsf T}\in\mathbb{R}_{+}^{N_c}$ collect the corresponding aggregation coefficients and interaction strengths.
Accordingly, the field mapping in (\ref{basicFieldMapping}) becomes
\begin{IEEEeqnarray}{rCl}
	\mathcal{G}_{\bm{\Theta}_t}(\cdot): \bigl(\mathbf{q}(t),\bm{\omega}_i,d_{ij}\bigr)
	&\longmapsto& \bigl(\bm{\gamma}_{ij}(t),\bm{\sigma}_{ij}(t)\bigr).
	\label{finalMapping}
\end{IEEEeqnarray}
The absorption and transmittance relations carry over to the $n$-th downlink subcarrier at frequency $f_n^{\mathrm{D}}$, giving $\alpha_{ijn}(t)=1-\exp\bigl(-\sigma_{ijn}(t)\delta_{ij}\bigr)$, $\tau_{ijn}(t)=1-\alpha_{ijn}(t)$, and $T_{ijn}(t)=\prod_{k=1}^{j-1}\tau_{ikn}(t)$, with $T_{i1n}(t)=1$.

A straightforward MIMO extension \cite{Zhou2026f4,Zhou2026location} would require an $N_r\times N_t$ response matrix at every virtual radiator and downlink subcarrier, thereby replicating heavy computation throughout dense field rendering.
In contrast, we adopt a two-stage modeling approach that separates scalar field rendering from MIMO spatial unfolding.
The first stage integrates the contributions along each ray into a complex response $\rho_{in}(t)\in\mathbb{C}$ on the $n$-th subcarrier, given by
\begin{IEEEeqnarray}{rCl}
	\rho_{in}(t) &=& \sum_{j=1}^{N_s} T_{ijn}(t)\alpha_{ijn}(t)A\bigl(f_n^{\mathrm{D}},d_{ij}\bigr)
	\nonumber\\[-0.2em]
	&&\quad\times \Phi\bigl(f_n^{\mathrm{D}},d_{ij}\bigr)\gamma_{ijn}(t),\quad i=1,\ldots,N_a.
	\label{rayResponse}
\end{IEEEeqnarray}
These ray responses capture propagation along individual directions but do not yet model the amplitude and phase variations across antenna pairs.
The second stage thereby represents these spatial variations using weighted combinations of fixed array basis patterns, referred to as virtual beams.
To this end, we choose the columns of fixed two-dimensional discrete Fourier transform (DFT) dictionaries $\mathbf{F}_{\mathrm{R}}\in\mathbb{C}^{N_r\times N_r}$ and $\mathbf{F}_{\mathrm{T}}\in\mathbb{C}^{N_t\times N_t}$ as the receive and transmit basis patterns, respectively.
The complex weights of the receive-transmit pattern pairs are obtained from the ray responses as
\begin{IEEEeqnarray}{rCl}
	\mathbf{B}_n(t) &=& \sum_{i=1}^{N_a} \rho_{in}(t)\mathbf{g}^{\mathrm{R}}_i(t)\bigl(\mathbf{g}^{\mathrm{T}}_i(t)\bigr)^{\mathsf T},
	\label{beamDomainChannel}
\end{IEEEeqnarray}
where $\mathbf{g}^{\mathrm{R}}_i(t)\in\mathbb{C}^{N_r}$ and $\mathbf{g}^{\mathrm{T}}_i(t)\in\mathbb{C}^{N_t}$ denote the receive and transmit coefficient vectors for the $i$-th ray, characterizing its relative contributions across the receive and transmit virtual beams.
The resulting weight matrix $\mathbf{B}_n(t)\in\mathbb{C}^{N_r\times N_t}$ is then applied to the basis patterns, yielding
\begin{IEEEeqnarray}{rCl}\label{Unfolding}
	\widetilde{\mathbf{H}}^{\mathrm{D}}_n(t) &=& \mathbf{F}_{\mathrm{R}}\mathbf{B}_n(t)\mathbf{F}_{\mathrm{T}}^{\mathsf H}, \IEEEyesnumber\IEEEyessubnumber\label{antennaDomainUnfolding}\\
	\widetilde{\mathbf{H}}^{\mathrm{D}}_t &\triangleq& \left[\widetilde{\mathbf{H}}^{\mathrm{D}}_n(t)\right]_{n=1}^{N_c}, \IEEEyessubnumber\label{subcarrierStacking}
\end{IEEEeqnarray}
where $[\cdot]_{n=1}^{N_c}$ denotes stacking along the subcarrier dimension.

Since the same spatial coefficient vectors are shared across subcarriers, fine-grained amplitude and phase variations of individual antenna links may remain insufficiently modeled.
We therefore introduce a lightweight residual correction module to compensate for this mismatch:
\begin{IEEEeqnarray}{rCl}
	\widehat{\mathbf{H}}^{\mathrm{D}}_t &=& \widetilde{\mathbf{H}}^{\mathrm{D}}_t+\mathcal{R}_{\bm{\psi}}\bigl(\widetilde{\mathbf{H}}^{\mathrm{D}}_t,\mathbf{Y}_t\bigr),
	\label{refinedMIMOChannel}
\end{IEEEeqnarray}
where $\mathcal{R}_{\bm{\psi}}(\cdot)$ denotes the residual correction mapping and $\bm{\psi}$ denotes its parameters, included in the overall CKM parameters $\bm{\vartheta}$.

For the specified frequency bands, the implicit environment representation in (\ref{environmentConstruction}) can be expressed in terms of the dynamic field parameters and virtual-beam coefficients as
\begin{IEEEeqnarray}{rCl}
	\widehat{\mathbf{E}}_t = \mathcal{A}\bigl(\mathbf{Y}_t;\mathcal{D}\bigr)\triangleq\Bigl(\bm{\Theta}_t,\bigl\{\mathbf{g}^{\mathrm{R}}_i(t),\mathbf{g}^{\mathrm{T}}_i(t)\bigr\}_{i=1}^{N_a}\Bigr), \label{fieldEnvironmentRepresentation}
\end{IEEEeqnarray}
while  (\ref{finalMapping})-(\ref{refinedMIMOChannel}) jointly define the channel-knowledge mapping $\mathcal{P}(\cdot)$.
Composing $\mathcal{A}(\cdot;\cdot)$ in  (\ref{fieldEnvironmentRepresentation}) with $\mathcal{P}(\cdot)$ therefore yields the dynamic CKM mapping $\mathcal{C}(\cdot;\cdot)$ in (\ref{dynamicCKMDefinition}).

\begin{figure*}[t]
	\centering
	\includegraphics[width=0.8\textwidth]{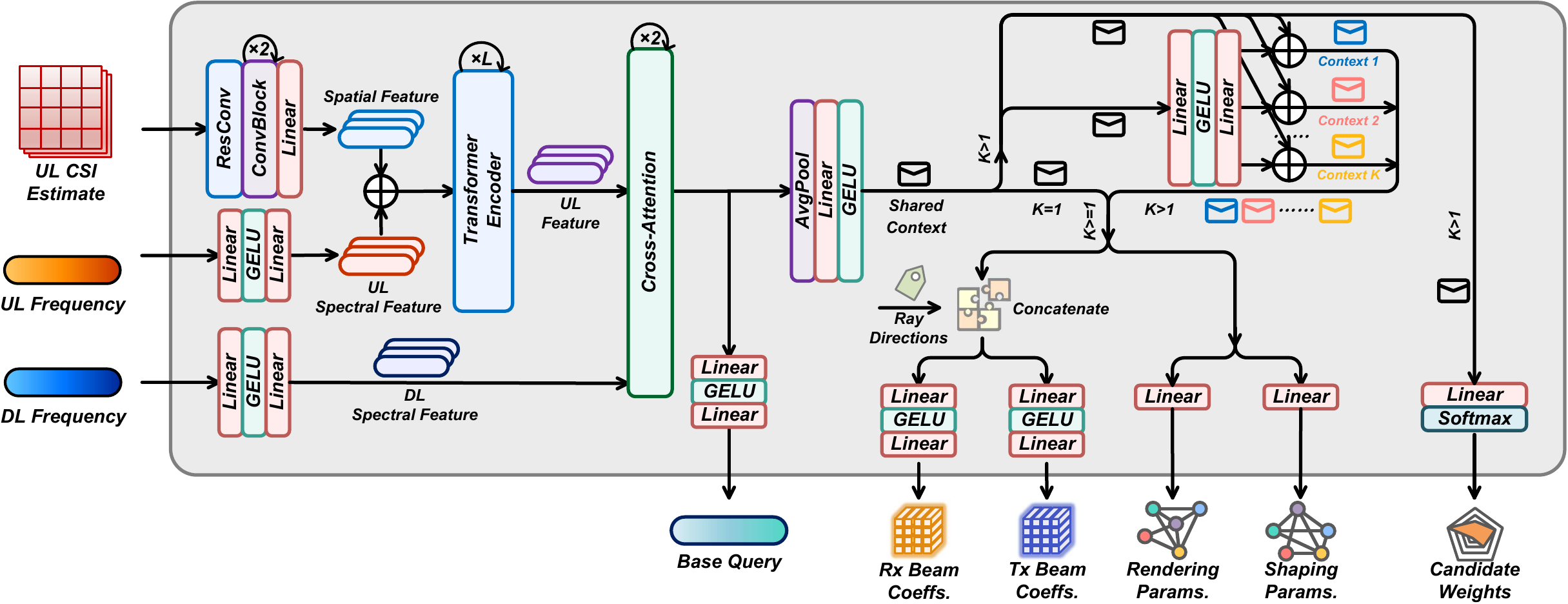}
	\captionsetup{font=footnotesize}
	\caption{The architecture of the DrafterNet.}
	\label{drafter}
\end{figure*}

\section{Framework of DRAFT} \label{methods}

In this section, we provide an in-depth elaboration on the proposed DRAFT and its implementation specifics.
For notational simplicity, the coherence-block index is omitted unless necessary.
The instantaneous uplink CSI observation and the corresponding downlink CSI prediction are denoted by
$\mathbf{Y}^{\mathrm{U}}\in\mathbb{C}^{N_c\times N_r\times N_t}$
and
$\widehat{\mathbf{H}}^{\mathrm{D}}\in\mathbb{C}^{N_c\times N_r\times N_t}$,
respectively.

\subsection{Construction Pipeline}

The overall construction pipeline of DRAFT is illustrated in Fig.~\ref{pipeline}.
It takes the instantaneous uplink CSI as the sole online channel observation and predicts the corresponding full downlink MIMO-OFDM CSI.
In addition, DRAFT incorporates the known uplink and downlink subcarrier frequencies, fixed spherical-Fibonacci ray directions \cite{Zhou2026f4}, and a deterministic radial grid.
These quantities are predefined system configurations rather than additional observations of the instantaneous propagation environment.
The proposed framework comprises five core inference stages:

\begin{itemize}
	\item \textbf{\textit{Regional Expert Routing:}}
	Each subregion is assigned a compact expert model to capture its local propagation characteristics.
	Only the corresponding expert model is activated per query, limiting the inference cost.
	
	\item \textbf{\textit{Dynamic Field Transformation:}}
	The RF radiance field is dynamically transformed according to the current uplink observation to account for instantaneous changes in the propagation environment.
	
	\item \textbf{\textit{Radiance Field Rendering:}}
	The transformed field characterizes virtual-radiator contributions across downlink subcarriers through scalar responses, allowing dense rendering to remain independent of the antenna-array size.
	
	\item \textbf{\textit{MIMO Spatial Unfolding:}}
	The scalar responses are unfolded to recover the amplitude and phase differences across antenna pairs, while residual refinement compensates for the remaining reconstruction mismatch.
	
	\item \textbf{\textit{Uncertainty-Aware Inference:}}
	Multiple candidate fields account for different downlink channels that are compatible with the same uplink observation, enabling both channel prediction and online assessment of prediction reliability.
\end{itemize}

\subsection{Dynamic Field Transformation}\label{hypernet}

We first describe the processing within a selected regional expert, while the routing strategy is detailed in Section~\ref{regionalExpert}.
To instantiate the mapping $\mathcal{A}(\cdot;\cdot)$ in (\ref{fieldEnvironmentRepresentation}), we design DrafterNet.
As illustrated in Fig.~\ref{drafter}, DrafterNet first performs spatial-spectral encoding (SSE), then uses the extracted features to generate the field parameters $\bm{\Theta}$, construct the field's base query $\mathbf{q}$, and predict the virtual-beam coefficients $\bigl\{\mathbf{g}^{\mathrm{R}}_i,\mathbf{g}^{\mathrm{T}}_i\bigr\}_{i=1}^{N_a}$.

\subsubsection{Spatial-Spectral Encoding}\label{stateEncoding}

The SSE module extracts propagation information from correlations across antennas and subcarriers.
For each uplink subcarrier, the real and imaginary CSI components are arranged according to the receive-array layout and processed by a residual convolutional block (ResConv), whose main branch comprises a depthwise convolution, a Gaussian error linear unit (GELU) activation, and a pointwise convolution.
The features are then rearranged according to the transmit-array layout and passed through two convolutional blocks (ConvBlocks), each comprising a two-dimensional convolution, group normalization (GN), and GELU activation.
The output is flattened and linearly projected into a spatial feature vector.

The jointly normalized uplink and downlink frequencies are embedded by separate multilayer perceptrons (MLPs), each comprising two linear layers separated by a GELU activation.
The uplink-frequency embeddings are added to the spatial features, and the resulting representations are passed through $L$ Transformer encoder blocks \cite{Vaswani2017attention} to obtain uplink spatial-spectral features.
These features and the downlink-frequency embeddings are then fed into two successive cross-attention blocks \cite{Vaswani2017attention} to capture uplink-downlink spectral correlations.
Using the uplink features as keys and values, these blocks aggregate relevant uplink information for each downlink subcarrier.
The SSE output is expressed as
\begin{IEEEeqnarray}{rCl}
	\mathbf{C} &=& \mathcal{E}_{\mathrm{SS}}\bigl(\mathbf{Y}^{\mathrm{U}},\mathbf{f}^{\mathrm{U}},\mathbf{f}^{\mathrm{D}}\bigr), \label{carrierEncoding}
\end{IEEEeqnarray}
where $\mathcal{E}_{\mathrm{SS}}(\cdot)$ denotes the SSE mapping and $\mathbf{C}$ collects the spatial-spectral features of the target downlink subcarriers.

\subsubsection{Field Context Extraction}\label{contextExtraction}

The SSE output features are combined by average pooling and then passed through a linear layer with GELU activation to obtain a field context vector $\mathbf{c}^{\mathrm{ctx}}$.
This context is used to generate the field parameters $\bm{\Theta}$ in (\ref{finalMapping}).
Specifically, $\bm{\Theta}$ comprises the query-deformation parameters $\bm{\theta}^{\mathrm{shape}}$ and rendering parameters $\bm{\theta}^{\mathrm{render}}$, generated from $\mathbf{c}^{\mathrm{ctx}}$ by two parallel linear layers.
The former determine the query shaping filter, while the latter parameterize the field network, the designs of which are detailed in Sections~\ref{queryDeformation} and~\ref{fieldRendering}, respectively.

\subsubsection{Base Query Generation}\label{baseQuery}

In parallel with context extraction, the features in $\mathbf{C}$ are used to construct the field's base query in (\ref{finalMapping}).
Each subcarrier feature is passed through two linear layers separated by a GELU activation to obtain a $D_q$-dimensional query vector.
Concatenating these vectors yields the base query $\mathbf{q}\in\mathbb{R}^{N_cD_q}$, which is subsequently deformed for individual virtual radiators, as described in Section~\ref{queryDeformation}.

\subsubsection{Virtual Beam Mapping}\label{virtualBeamMapping}

To obtain the spatial coefficients required by (\ref{beamDomainChannel}), the field context $\mathbf{c}^{\mathrm{ctx}}$ is concatenated with each normalized ray direction $\widehat{\bm{\omega}}_i$ and fed into separate receive and transmit branches.
Each branch comprises two linear layers separated by a GELU activation.
The two outputs encode the real and imaginary parts of $\mathbf{g}^{\mathrm{R}}_i$ and $\mathbf{g}^{\mathrm{T}}_i$, respectively.
The receive vector is normalized to unit Euclidean norm to reduce the scaling ambiguity between the two branches, while the transmit vector is scaled by $1/\sqrt{N_a}$ to control the scale of ray aggregation.
These coefficients weight the fixed DFT virtual beams defined in Section~\ref{extendField} and are shared across subcarriers for subsequent MIMO spatial unfolding.

\subsection{Radiance Field Rendering}\label{tinyRenderer}

\begin{figure}[t]
	\centering
	\includegraphics[width=0.45\textwidth]{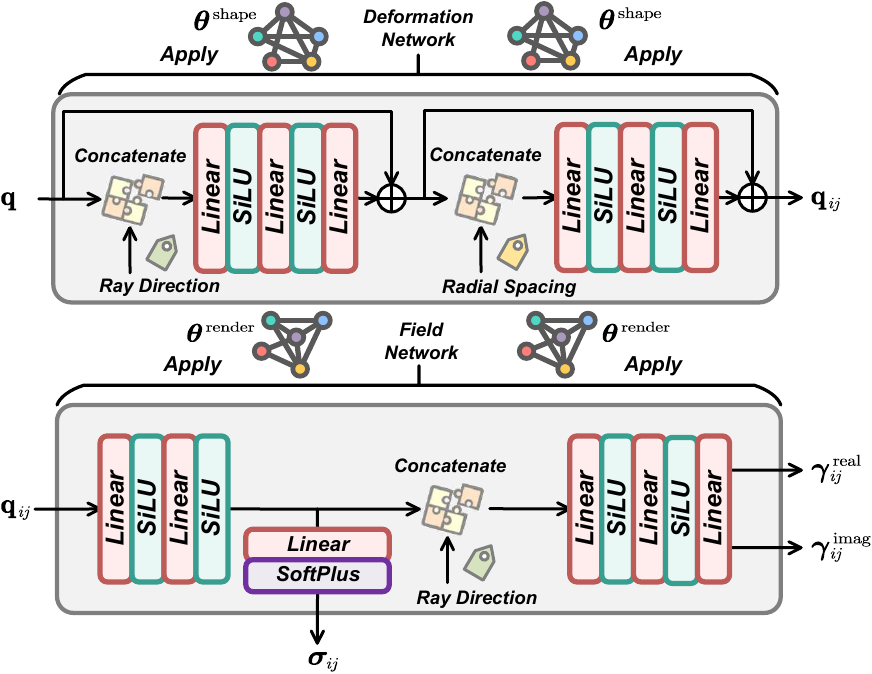}
	\captionsetup{font=footnotesize}
	\caption{The architecture of the deformation network and field network.}
	\label{tinyrenderer}
\end{figure}

At Stage~3 of Fig.~\ref{pipeline}, the deformation network and field network shown in Fig.~\ref{tinyrenderer} use the base query $\mathbf{q}$ and field parameters $\bm{\Theta}$ supplied by DrafterNet to implement the field mapping in (\ref{finalMapping}) at the sampled virtual radiators.
The deformation network comprises angular and radial deformation branches, while the field network contains interaction-strength and complex-aggregation branches.
Each deformation or rendering branch contains three linear layers with sigmoid linear unit (SiLU) activations after the first two.

\subsubsection{Query Deformation}\label{queryDeformation}

To distinguish virtual radiators according to their directions and distances, the base query undergoes successive angular and radial deformations specified by $\bm{\theta}^{\mathrm{shape}}$.
First, the angular network $\mathcal{S}^{\mathrm{ang}}(\cdot)$ processes the concatenation of $\mathbf{q}$ and the normalized ray direction $\widehat{\bm{\omega}}_i$.
Its output is added to the base query, yielding
\begin{IEEEeqnarray}{rCl}
	\mathbf{q}^{\mathrm{ang}}_i &=& \mathbf{q}+\mathcal{S}^{\mathrm{ang}}\bigl(\mathbf{q},\widehat{\bm{\omega}}_i\bigr). \label{angularDeformation}
\end{IEEEeqnarray}
For radial deformation, we use the normalized distance $\bar{d}_{ij}=d_{ij}/d_{iN_s}$ and the spacing $\Delta\bar{d}_{ij}=\bar{d}_{ij}-\bar{d}_{i,j-1}$ for $j>1$, with $\Delta\bar{d}_{i1}=0$.
The radial network $\mathcal{S}^{\mathrm{rad}}(\cdot)$ processes their concatenation with $\mathbf{q}^{\mathrm{ang}}_i$ and generates a further query adjustment:
\begin{IEEEeqnarray}{rCl}
	\mathbf{q}_{ij} &=& \mathbf{q}^{\mathrm{ang}}_i+\mathcal{S}^{\mathrm{rad}}\bigl(\mathbf{q}^{\mathrm{ang}}_i,\bar{d}_{ij},\Delta\bar{d}_{ij}\bigr). \label{radialDeformation}
\end{IEEEeqnarray}

\subsubsection{Field Response Prediction}\label{fieldRendering}

The two rendering branches specified by $\bm{\theta}^{\mathrm{render}}$ convert each deformed query into interaction strengths and complex aggregation coefficients.
The query $\mathbf{q}_{ij}$ first enters the interaction-strength branch, whose linear output layer is followed by Softplus activation to produce nonnegative interaction strengths $\bm{\sigma}_{ij}$ for all target downlink subcarriers.
To further capture directional dependence, the features from its last hidden layer are concatenated with $\widehat{\bm{\omega}}_i$ and fed into the complex-aggregation branch.
The outputs specify the real and imaginary parts of $\bm{\gamma}_{ij}$ across the target subcarriers.
The resulting $\bm{\sigma}_{ij}$ and $\bm{\gamma}_{ij}$ are then used for ray integration and MIMO spatial unfolding, as described in Section~\ref{spatialUnfolding}.

\subsection{MIMO Spatial Unfolding}\label{spatialUnfolding}

As illustrated in Stage~4 of Fig.~\ref{pipeline}, MIMO spatial unfolding converts the scalar responses associated with individual rays into predictions for all antenna pairs, thereby avoiding repeated antenna-domain computation at every virtual radiator.

\subsubsection{Channel Reconstruction}\label{beamAggregation}

\begin{figure}[t]
	\centering
	\includegraphics[width=0.45\textwidth]{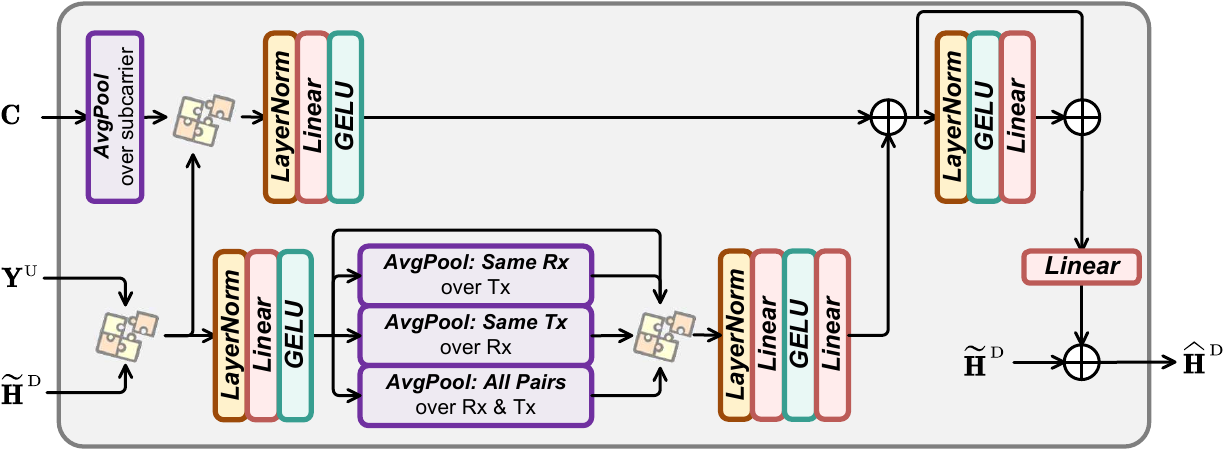}
	\captionsetup{font=footnotesize}
	\caption{The architecture of the residual refiner.}
	\label{refiner}
\end{figure}

Using $\bm{\sigma}_{ij}$ and $\bm{\gamma}_{ij}$ from the field network, we integrate the virtual-radiator contributions along each ray according to (\ref{rayResponse}).
The resulting ray responses $\rho_{in}$ are combined with the virtual-beam coefficients $\mathbf{g}^{\mathrm{R}}_i$ and $\mathbf{g}^{\mathrm{T}}_i$ generated in Section~\ref{virtualBeamMapping}, yielding $\mathbf{B}_n$ through (\ref{beamDomainChannel}).
The fixed DFT dictionaries $\mathbf{F}_{\mathrm{R}}$ and $\mathbf{F}_{\mathrm{T}}$ then unfold $\mathbf{B}_n$ into the antenna-domain channel $\widetilde{\mathbf{H}}^{\mathrm{D}}_n$.
Stacking the reconstructed channels across all downlink subcarriers yields $\widetilde{\mathbf{H}}^{\mathrm{D}}$, as specified in (\ref{Unfolding}).

\subsubsection{Residual Refinement}\label{residualRefiner}

To compensate for residual amplitude and phase mismatches, we implement $\mathcal{R}_{\bm{\psi}}(\cdot)$ in (\ref{refinedMIMOChannel}) using the network shown in Fig.~\ref{refiner}, whose parameters are shared across all receive-transmit antenna pairs.
For receive antenna $u$ and transmit antenna $v$, we collect the corresponding channel coefficients across all subcarriers from $\mathbf{Y}^{\mathrm{U}}$ and $\widetilde{\mathbf{H}}^{\mathrm{D}}$, and concatenate their real and imaginary parts into $\mathbf{h}_{uv}\in\mathbb{R}^{4N_c}$.
The SSE features $\mathbf{C}$ are averaged across subcarriers and concatenated with $\mathbf{h}_{uv}$.
The combined input is processed by layer normalization (LN), a linear layer, and a GELU activation in the local branch.

In parallel, the context branch processes $\mathbf{h}_{uv}$ through LN, a linear layer, and GELU activation to obtain a feature $\mathbf{x}_{uv}$.
Average pooling is then applied across transmit antennas for each receive antenna, across receive antennas for each transmit antenna, and across the entire array.
For each antenna pair $(u,v)$, the three corresponding pooled features are concatenated with $\mathbf{x}_{uv}$ and passed through LN and two linear layers separated by a GELU activation.

The two branch outputs are added element-wise and processed by a residual block whose main branch comprises LN, GELU activation, and a linear layer.
A final linear layer predicts the real and imaginary correction terms for all subcarriers of each antenna pair.
The resulting complex corrections are assembled across antenna pairs and added to $\widetilde{\mathbf{H}}^{\mathrm{D}}$ according to (\ref{refinedMIMOChannel}), yielding $\widehat{\mathbf{H}}^{\mathrm{D}}$.
 The weights and biases of the final layer are initialized to zero, ensuring that refinement starts from a zero correction.

\subsection{Uncertainty-Aware Learning}\label{uncertaintyLearning}

The uplink observation may not uniquely distinguish dynamic propagation states that correspond to different downlink channels.
To represent these alternatives and assess prediction reliability, DRAFT combines multiple candidate predictions and measures their disagreement in Stage~5 of Fig.~\ref{pipeline}.

\subsubsection{Uncertainty Analysis}\label{uncertaintyAnalysis}

Under the squared Frobenius loss, the optimal predictor for an observation $\mathbf{Y}^{\mathrm{U}}=\mathbf{y}$ is the conditional mean $f^{*}(\mathbf{y})=\mathbb{E}[\mathbf{H}^{\mathrm{D}}\mid\mathbf{Y}^{\mathrm{U}}=\mathbf{y}]$.
The remaining conditional risk can be expressed for any $K\geq2$ as
\begin{IEEEeqnarray}{rCl}
	\mathcal{R}^{*}(\mathbf{y}) &=& \mathbb{E}\!\left[\left\|\mathbf{H}^{\mathrm{D}}-f^{*}(\mathbf{y})\right\|_F^2\mid\mathbf{Y}^{\mathrm{U}}=\mathbf{y}\right] \IEEEyesnumber\IEEEyessubnumber\label{conditionalRisk}\\
	&=& \frac{\sum_{k<\ell}\mathbb{E}\!\left[\left\|\mathbf{H}^{\mathrm{D}}_k-\mathbf{H}^{\mathrm{D}}_{\ell}\right\|_F^2\mid\mathbf{Y}^{\mathrm{U}}=\mathbf{y}\right]}{K(K-1)}, \IEEEyessubnumber\label{pairwiseRiskIdentity}
\end{IEEEeqnarray}
where $\{\mathbf{H}^{\mathrm{D}}_k\}_{k=1}^{K}$ are independent draws from $p(\mathbf{H}^{\mathrm{D}}\mid\mathbf{Y}^{\mathrm{U}}=\mathbf{y})$, and the summation covers all $1\leq k<\ell\leq K$.
This risk can vary across observations, and (\ref{pairwiseRiskIdentity}) relates it to the average pairwise difference among compatible downlink channels.
This relationship motivates assessing uncertainty through the disagreement among candidate CSI predictions.

\subsubsection{Multi-Hypothesis Radiance Fields}\label{multiHypothesis}

As illustrated in Fig.~\ref{drafter}, the shared field context $\mathbf{c}^{\mathrm{ctx}}$ passes through two linear layers separated by a GELU activation to generate $K$ context adjustments $\Delta\mathbf{c}^{\mathrm{ctx}}_k$.
The candidate contexts are formed as
\begin{IEEEeqnarray}{rCl}
	\mathbf{c}^{\mathrm{ctx}}_k &=& \mathbf{c}^{\mathrm{ctx}}+\Delta\mathbf{c}^{\mathrm{ctx}}_k+\mathbf{e}_k,\quad k=1,\ldots,K, \label{candidateContext}
\end{IEEEeqnarray}
where $\mathbf{e}_k$ is a fixed identity encoding that distinguishes the candidate contexts.
Its $d$-th component is defined as
\begin{IEEEeqnarray}{rCl}
	[\mathbf{e}_k]_d &=& 0.1\cos\!\left(\frac{2\pi(k-\frac{1}{2})(d-\frac{1}{2})}{K}\right). \label{candidateIdentity}
\end{IEEEeqnarray}
Each $\mathbf{c}^{\mathrm{ctx}}_k$ replaces $\mathbf{c}^{\mathrm{ctx}}$ in the field-parameter and virtual-beam branches, generating $\bm{\Theta}_k$ and $\{\mathbf{g}^{\mathrm{R}}_{i,k},\mathbf{g}^{\mathrm{T}}_{i,k}\}_{i=1}^{N_a}$.
Using the shared base query $\mathbf{q}$, each candidate follows the rendering and spatial-unfolding procedures in Sections~\ref{tinyRenderer} and~\ref{spatialUnfolding}, including residual refinement, to produce $\widehat{\mathbf{H}}^{\mathrm{D}}_k$.

In parallel, a linear layer followed by softmax maps $\mathbf{c}^{\mathrm{ctx}}$ to the mixture weights $\bm{\pi}=[\pi_1,\ldots,\pi_K]^{\mathsf T}$, with $\pi_k\geq0$ and $\sum_{k=1}^{K}\pi_k=1$.
Each weight is shared across all subcarriers and antenna pairs of its candidate, yielding the fused prediction
\begin{IEEEeqnarray}{rCl}
	\overline{\mathbf{H}}^{\mathrm{D}} &=& \sum_{k=1}^{K}\pi_k\widehat{\mathbf{H}}^{\mathrm{D}}_k. \label{mixturePrediction}
\end{IEEEeqnarray}

\subsubsection{Loss Function}\label{uncertaintyTraining}

We train the candidate fields and mixture weights jointly using normalized mean squared error (NMSE).
For candidate $k$, the loss is averaged over subcarriers as
\begin{IEEEeqnarray}{rCl}
	\ell_{k} &=& \frac{1}{N_c}\sum_{n=1}^{N_c}\frac{\bigl\|\widehat{\mathbf{H}}^{\mathrm{D}}_{k,n}-\mathbf{H}^{\mathrm{D}}_{n}\bigr\|_F^2}{\|\mathbf{H}^{\mathrm{D}}_{n}\|_F^2}, \label{draftNMSE}
\end{IEEEeqnarray}
where $\widehat{\mathbf{H}}^{\mathrm{D}}_{b,k,n}$ and $\mathbf{H}^{\mathrm{D}}_{b,n}$ denote the predicted and target channel matrices on subcarrier $n$, respectively.
The candidate losses are then combined through the weighted soft minimum:
\begin{IEEEeqnarray}{rCl}
	\mathcal{L}_{\mathrm{mix}} &=& -T\log\!\left[\sum_{k=1}^{K}\pi_{k}\exp\!\left(-\frac{\ell_{k}}{T}\right)\right], \label{softMinLoss}
\end{IEEEeqnarray}
where $T>0$ is a temperature coefficient, with a smaller $T$ placing greater emphasis on candidates with lower NMSE.
Replacing the candidate prediction in (\ref{draftNMSE}) with the fused prediction $\overline{\mathbf{H}}^{\mathrm{D}}$ gives $\mathcal{L}_{\mathrm{mean}}$.
The overall training objective is
\begin{IEEEeqnarray}{rCl}
	\mathcal{L} &=& \frac{1}{2}\bigl(\mathcal{L}_{\mathrm{mix}}+\mathcal{L}_{\mathrm{mean}}\bigr). \label{probabilisticLoss}
\end{IEEEeqnarray}
The soft-minimum term encourages specialization among candidate fields by emphasizing the candidates that better match the target channel, while $\mathcal{L}_{\mathrm{mean}}$ directly optimizes the fused CSI prediction used during inference.

\subsubsection{Uncertainty Assessment}\label{uncertaintyAssessment}

For each online observation, we measure the disagreement among the refined candidate predictions using
\begin{IEEEeqnarray}{rCl}
	U &=& \frac{\sum_{k=1}^{K}\pi_k\bigl\|\widehat{\mathbf{H}}^{\mathrm{D}}_k-\overline{\mathbf{H}}^{\mathrm{D}}\bigr\|_F^2}{\|\overline{\mathbf{H}}^{\mathrm{D}}\|_F^2}. \label{uncertaintyScore}
\end{IEEEeqnarray}
The numerator measures the weighted differences between the candidate predictions and their fused prediction.
Normalization by the predicted channel energy reduces the influence of the overall channel strength.
A larger $U$ indicates stronger candidate disagreement and serves as an indicator of prediction risk.
Since $U$ requires only the candidate predictions and mixture weights, it can be evaluated online without ground-truth downlink CSI.

\subsection{Regional Expert Routing}\label{regionalExpert}

To accommodate the spatial heterogeneity of large service areas, DRAFT partitions the coverage region into subregions and assigns a compact expert model to each subregion.
Given a coarse region index $\kappa$, only the corresponding expert model with learned parameters $\bm{\vartheta}_{\kappa}$ is activated:
\begin{IEEEeqnarray}{rCl}
	\widehat{\mathbf{H}}^{\mathrm{D}} &=& \mathcal{C}_{\bm{\vartheta}_{\kappa}}\bigl(\mathbf{Y}^{\mathrm{U}}\bigr). \label{regionalInference}
\end{IEEEeqnarray}
The expert models are trained independently using channel observations from their respective subregions.

A model-scale coefficient $s$ controls the complexity of each expert model.
The number of uplink Transformer encoder blocks and the hidden widths of the deformation and field networks are approximately scaled by $s$, whereas the residual-refiner width is scaled by $\sqrt{s}$ since its dominant parameter count grows quadratically with the hidden width.

\section{Simulation Results} \label{Simulation}
In this section, we evaluate DRAFT through experiments on both simulated and real-world MIMO-OFDM channel datasets.

\begin{table}[t]
	\centering
	\caption{Default configurations of DRAFT}
	\label{tab:draft_config}
	\scriptsize
	\renewcommand{\arraystretch}{1.1}
	\begin{tabular}{@{}ll@{}}
		\toprule
		\textbf{Parameter} & \textbf{Setting} \\
		\midrule
		Optimizer & Adam \\
		Initial learning rate & $5\times10^{-5}$ \\
		Weight decay & $10^{-4}$ \\
		Batch size & $8$ \\
		Training epochs per expert & $200$ \\
		Learning-rate scheduler & ReduceLROnPlateau \\
		Scheduler patience & $1$ validation check \\
		Learning-rate reduction factor & $0.9$ \\
		Validation interval & $5$ epochs \\
		Regional partition & $2\times2$ (Sim.); $1\times2$ (Real.) \\
		Model-scale coefficient $s$ & $0.25$ (Sim.); $0.5$ (Real.) \\
		Number of candidates $K$ & $2$ \\
		Soft-min temperature $T$ & $0.01$ \\
		Number of rays $N_a$ & $24$ \\
		Radiators per ray $N_s$ & $32$ \\
		Radial sampling range & $[0.01,9]$ m \\
		\bottomrule
	\end{tabular}
\end{table}

\subsection{Simulation Setup}
\subsubsection{Datasets}

\begin{figure*}[t]
	\centering
	\includegraphics[width=0.85\linewidth]{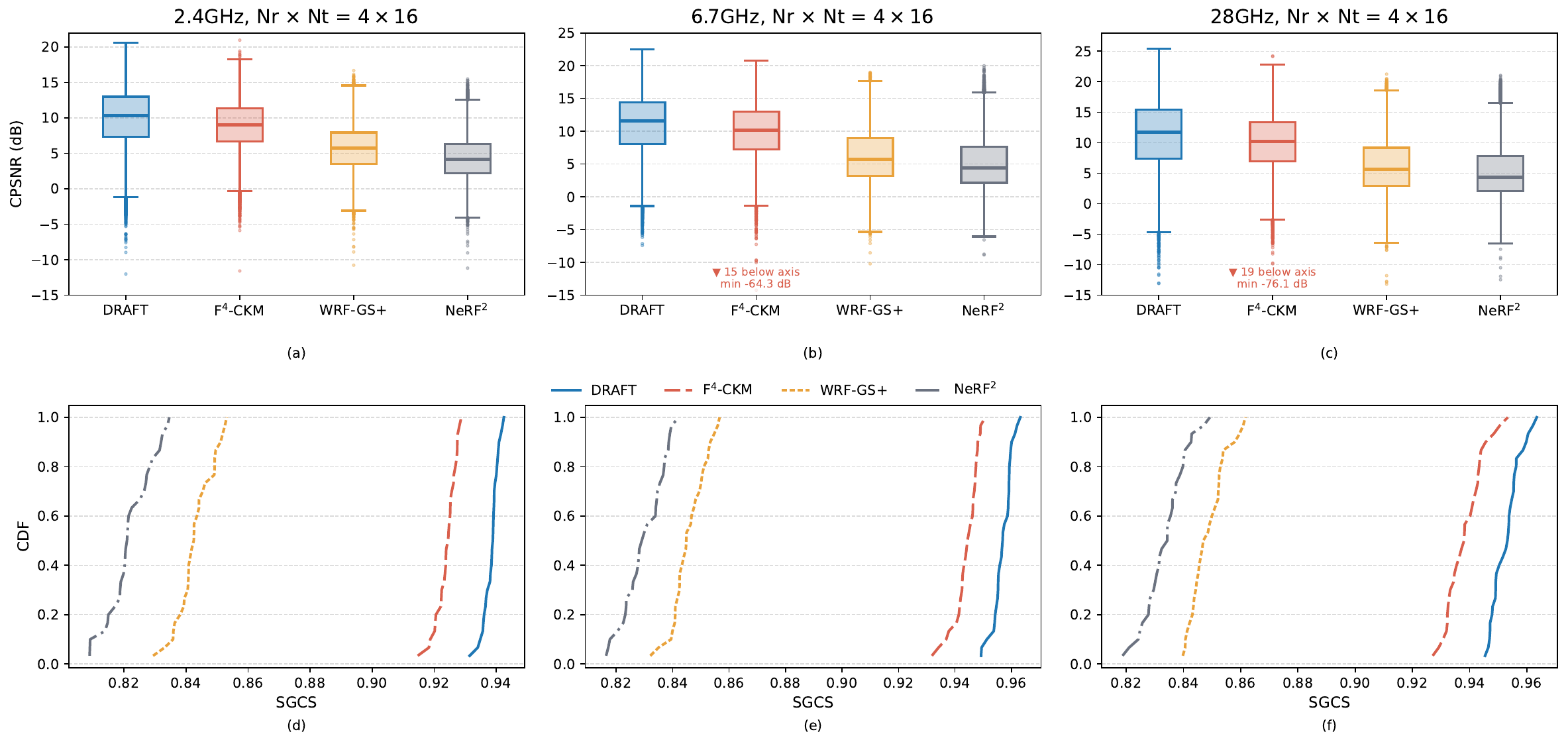}
	\captionsetup{font=footnotesize}
	\caption{Channel prediction accuracy at different frequency bands: (a)-(c) sample-level CPSNR boxplots; (d)-(f) snapshot-level SGCS CDFs. Each snapshot represents the scene at one time instant, with SGCS averaged over all sampled UE locations.}
	\label{exp01_multiband_2x3}
\end{figure*}

\begin{itemize}
	\item \textbf{\textit{Simulated Dataset.}}
	We construct a dynamic outdoor channel dataset using the Sionna ray-tracing platform \cite{Hoydis2023sionna}.
	We simulate vehicle and pedestrian motion over $20$-s periods, termed episodes, while keeping the buildings, BS, and sampled UE positions fixed within each episode.
	Vehicles travel at $10$ m/s and pedestrians at $1.1$--$1.3$ m/s, with randomized initial positions and arrival times across episodes.
	Uplink and downlink CSI are recomputed by ray tracing every $2$ s using the updated scene, capturing changes in blockage and multipath propagation at the same UE locations.
	
	The BS and UE employ $4\times4$ and $2\times2$ uniform planar arrays (UPAs), respectively.
	Datasets are generated at the $2.4$, $6.7$, and $28$ GHz bands, with a $50$ MHz separation between the uplink and downlink center frequencies.
	Each link contains $52$ subcarriers spaced $312.5$ kHz apart.
	For each frequency band, we generate $20$ episodes, each comprising $10$ sequential snapshots with $1,000$ sampled UE positions per snapshot, yielding $200,000$ uplink-downlink channel pairs.
	The episodes are divided into $16$, $1$, and $3$ for training, validation, and testing, respectively.
	Training samples at positions appearing in either the validation or test set are excluded, leaving $122,020$, $10,000$, and $30,000$ samples in the three sets, respectively.
	Uplink estimates are obtained by adding complex Gaussian noise at an SNR of $10$ dB.
	
	\item \textbf{\textit{Real-World Dataset.}}
	We further evaluate DRAFT using measured MIMO channels collected over two measurement runs, where channel variations mainly arise from receiver motion.
	The measurements span $288$ subcarriers with $30$ kHz spacing, and we retain $16$ receive and $256$ transmit antenna ports for evaluation.
	Within each snapshot, the lowest and highest $52$ subcarriers are selected as the observed and target bands, respectively.
	Their center frequencies are separated by $7.08$ MHz, forming a cross-subband channel prediction task.
	Each measurement run is chronologically divided into training, validation, and test sets with a $70\%/10\%/20\%$ ratio, resulting in $2,794$, $399$, and $799$ snapshots in total.
	No additional noise is injected into the measured channels.
\end{itemize}

\subsubsection{Metrics}
We employ two metrics to evaluate prediction accuracy: channel prediction signal-to-noise ratio (CPSNR) and square generalized cosine similarity (SGCS).
The CPSNR is defined as
\begin{IEEEeqnarray}{rCl}
	\mathrm{CPSNR}\,\,(\mathrm{dB}) = -10\log_{10}(\frac{||\mathbf{\hat{H}}^\mathrm{D}-\mathbf{H}^\mathrm{D}||^2}{||\mathbf{H}^\mathrm{D}||^2}),
\end{IEEEeqnarray}
where $\hat{\mathbf{H}}^\mathrm{D}$ and $\mathbf{H}^\mathrm{D}$ represent the predicted and ground-truth downlink CSI, respectively.
A higher CPSNR indicates a more accurate prediction.
Additionally, the SGCS metric, which evaluates angular-domain similarity between the predicted and ground-truth CSI, is given by
\begin{IEEEeqnarray}{rCl}
	\mathrm{SGCS} = \frac{1}{N_c}\sum_{i=1}^{N_c}{\frac{||\mathbf{w}_{i}^{H}\hat{\mathbf{w}}_i||^2}{||\mathbf{w}_i||^2||\hat{\mathbf{w}}_i||^2}},
\end{IEEEeqnarray}
where $\hat{\mathbf{w}}$ and $\mathbf{w}$ denote the ideal eigenvectors derived from the predicted and ground-truth CSI matrices, respectively.
A higher SGCS indicates greater angular-domain consistency, which is particularly relevant to beamforming performance in MIMO systems.

For CKM visualization, the channel gain at each sampled UE location is computed from the average power over all subcarriers and antenna pairs:
\begin{IEEEeqnarray}{rCl}
	G_t &=& 10\log_{10}\left(
	\frac{\|\mathbf{H}^{\mathrm{D}}_t\|_F^2}{N_cN_rN_t}
	\right).
	\label{channelGain}
\end{IEEEeqnarray}
Here, $G_t$ is expressed in dB, and the predicted gain is obtained by applying the same expression to the predicted CSI.

\subsubsection{Baselines}
We compare DRAFT with the following three baselines.
\begin{itemize}
	\item \textbf{F$^4$-CKM} \cite{Zhou2026f4}:
	An RF radiance field framework that predicts full downlink CSI from uplink observations by exploiting correlations across antennas and subcarriers.
	We use the authors' released implementation.
	
	\item \textbf{WRF-GS+} \cite{Wen2026wrf}:
	An enhanced variant of WRF-GS that employs deformable 3D Gaussians to represent static and dynamic components of RF radiance fields.
	We reproduce its CSI prediction variant based on the published formulation and publicly available Gaussian rendering code.
	
	\item \textbf{NeRF$^2$} \cite{Zhao2023nerf2}:
	A NeRF-based method that models RF propagation to infer downlink CSI from uplink observations.
	We use the authors' open-source implementation.
\end{itemize}

\subsubsection{Implementation Details}

We implement DRAFT and all baselines in PyTorch.
Experiments on the simulated dataset are conducted on a server equipped with a 2.60 GHz Intel Xeon Platinum 8350C CPU and an NVIDIA GeForce RTX 4090 GPU.
The real-world experiments are conducted on a server hosting a 2.60 GHz Intel Xeon Gold 6132 CPU and an NVIDIA Tesla V100-SXM2-16GB GPU.
The default training and model configurations of DRAFT are summarized in Table~\ref{tab:draft_config}, with ``Sim.'' and ``Real.'' denoting the simulated and real-world datasets, respectively.
{The code is available at: \url{https://github.com/kqzzzz/DRAFT}.}

\begin{figure}[t]
	\centering
	\begin{subfigure}[b]{0.45\textwidth}
		\includegraphics[width=\textwidth]{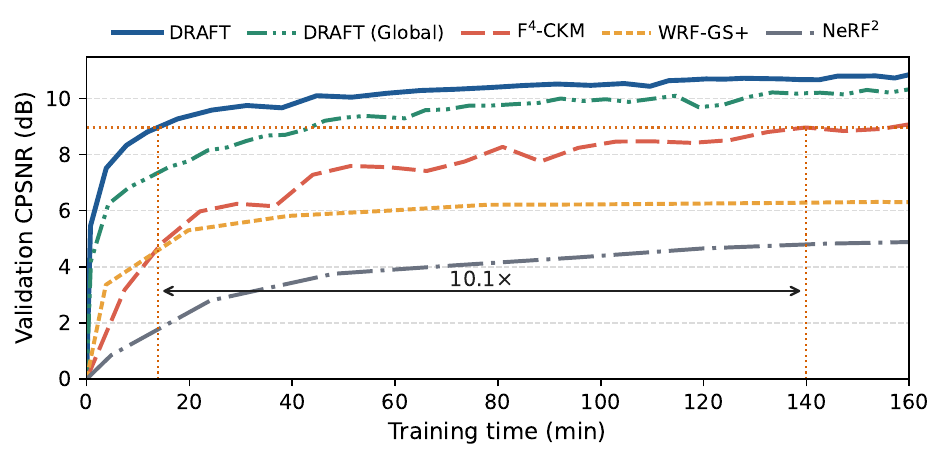}
		\caption{}
		\label{exp02_cpsnr_convergence}
	\end{subfigure}
	
	\begin{subfigure}[b]{0.45\textwidth}
		\includegraphics[width=\textwidth]{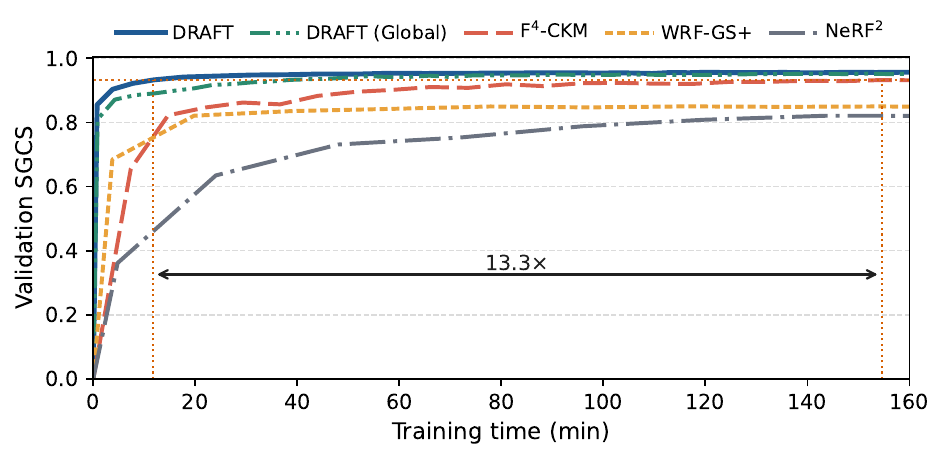}
		\caption{}
		\label{exp02_sgcs_convergence}
	\end{subfigure}
	
	\captionsetup{font=footnotesize}
	\caption{Comparison of training efficiency on (a) the CPSNR performance and (b) the SGCS performance.}
	\label{exp02_training_efficiency}
\end{figure}

\subsection{Evaluation over Simulated Datasets}

Fig.~\ref{exp01_multiband_2x3} compares the channel prediction accuracy across the $2.4$, $6.7$, and $28$ GHz bands, with a separately trained model for each band.
DRAFT achieves the highest median CPSNR in all three bands, outperforming F$^4$-CKM by approximately $1.3$-$1.5$ dB and showing larger gains over WRF-GS+ and NeRF$^2$.
The SGCS CDFs also consistently lie to the right of those of the baselines, indicating more accurate spatial channel reconstruction.
These results demonstrate that DRAFT effectively captures dynamic propagation characteristics across different frequency bands.

Fig.~\ref{exp02_training_efficiency} compares the training efficiency of DRAFT and the baselines.
The curves report validation CPSNR and SGCS against cumulative training time, excluding the time spent on validation.
For DRAFT, the cumulative training time is recorded separately for each regional expert, and the longest duration among them represents the completion time under ideal parallel training.
We also include DRAFT (Global), which uses a single model for the entire service region, to evaluate training efficiency without parallel regional training.
It is worth noting that all methods use the same learning rate and batch size.
At the marked CPSNR and SGCS levels, DRAFT reaches the reference accuracy $10.1$ and $13.3$ times faster than F$^4$-CKM, respectively, and its performance continues to improve with further training.
These results demonstrate both rapid convergence and higher final prediction accuracy.

\subsection{Complexity Analysis}

\renewcommand{\arraystretch}{1.2}
\begin{table}[t]\scriptsize
	\centering
	\caption{Latency and computational overhead comparison}  
	\label{exp03_complexity}
	\begin{tabular}{lccccc}
			\toprule
			\textbf{Method} & \makecell{\textbf{Latency} \\ \textbf{(ms)}} & \makecell{\textbf{FLOPs} \\ \textbf{(G)}} & \makecell{\textbf{Params (M)} \\ \textbf{active / stored}} & \makecell{\textbf{CPSNR} \\ \textbf{(dB) $\uparrow$}} & \textbf{SGCS} $\uparrow$\\
			\midrule
			DRAFT & $\mathbf{0.924}$  & $\mathbf{0.204}$ & $2.67/10.67$ & $\mathbf{10.94}$ & $\mathbf{0.9569}$ \\
			F$^4$-CKM & $11.864$  & $345.042$ & $3.77$ & $9.92$ & $0.9440$ \\
			WRF-GS+ & $6.193$  & $56.791$ & $6.37$ & $6.19$ & $0.8459$ \\
			NeRF$^2$ & $78.838$  & $982.599$ & $\mathbf{0.74}$ & $5.34$ & $0.8300$ \\
			\bottomrule
		\end{tabular}
\end{table}

\begin{figure}[t]
	\centering
	\begin{subfigure}[b]{0.45\textwidth}
		\includegraphics[width=\textwidth]{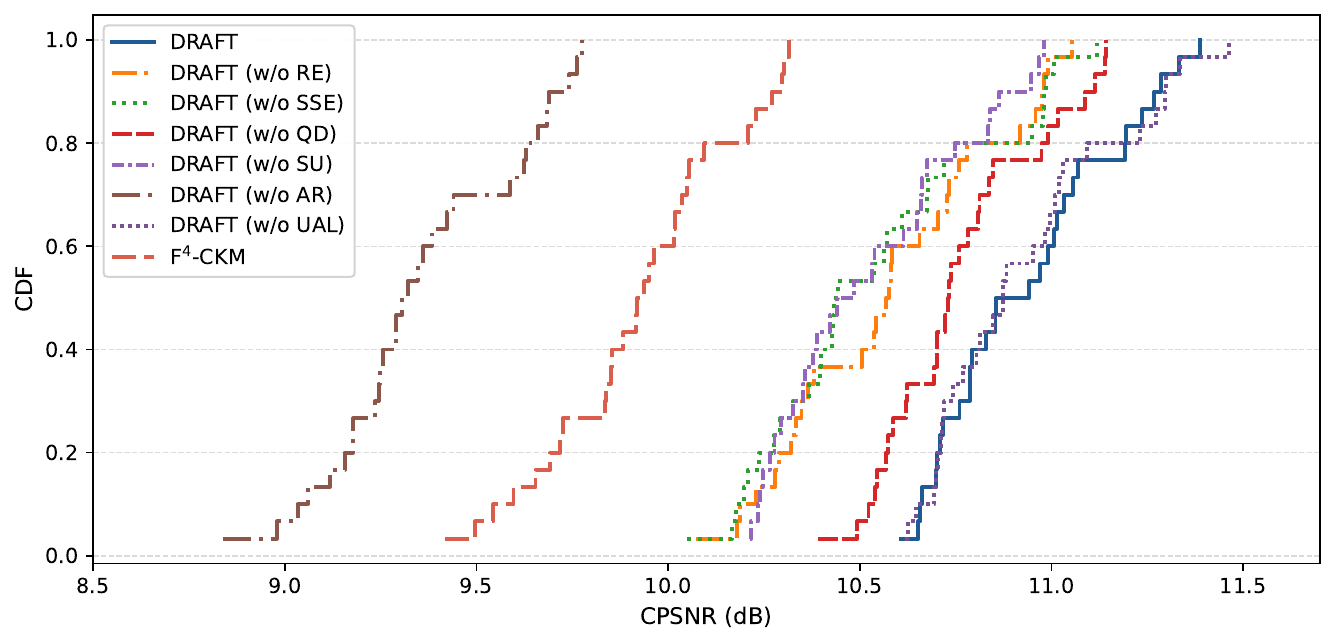}
		\caption{}
		\label{exp04_cpsnr_cdf}
	\end{subfigure}
	
	\begin{subfigure}[b]{0.45\textwidth}
		\includegraphics[width=\textwidth]{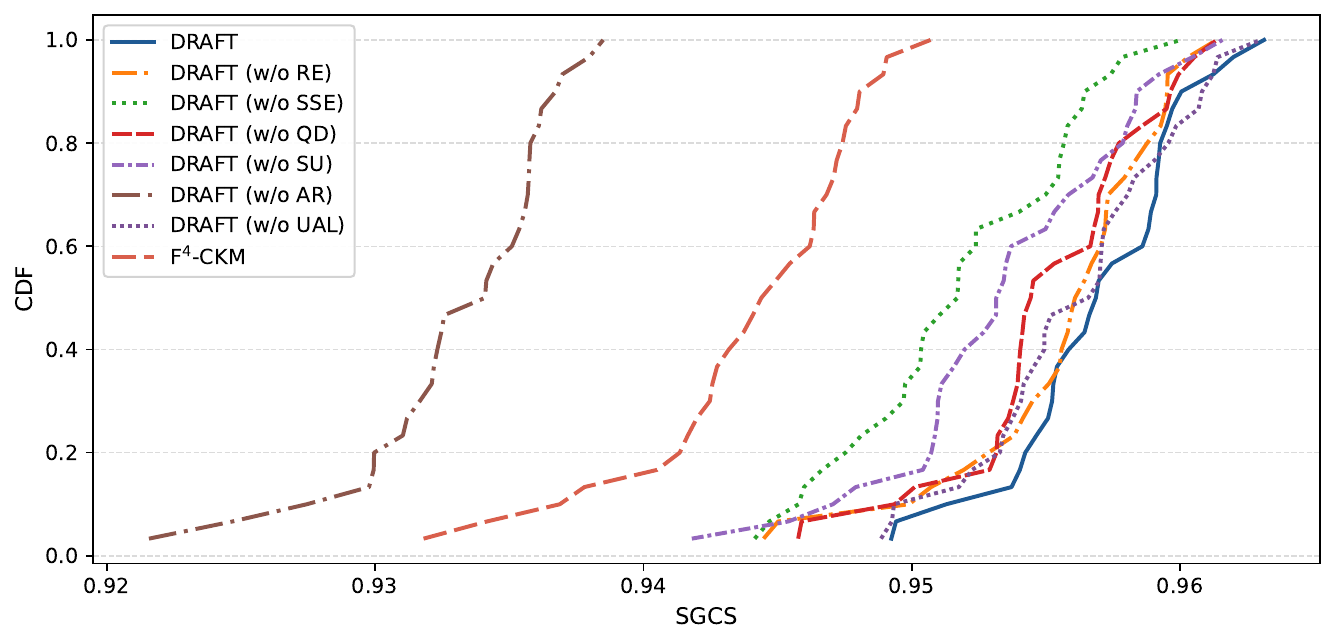}
		\caption{}
		\label{exp04_sgcs_cdf}
	\end{subfigure}
	
	\captionsetup{font=footnotesize}
	\caption{Ablation analysis on the snapshot-level (a) CPSNR performance and (b) SGCS performance.}
	\label{exp03_ablation_main}
\end{figure}

We analyze the computational complexity of DRAFT for a single online CSI query processed by one regional expert.
Let $W$ and $H$ denote the TinyRenderer width and antenna refiner width, respectively.
These dimensions vary with the model-scale coefficient, while the remaining network widths and depths are fixed.
Omitting constant factors and lower-order terms, the overall complexity is
\begin{IEEEeqnarray}{rCl}
	\mathcal{F}_{\mathrm{DRAFT}}
	&=&
	\mathcal{O}\Bigl(
	LN_c^2+KN_aN_sW(N_c+W)
	\nonumber\\
	&&\quad
	+KN_cN_rN_t(N_a+N_r+N_t)
	\nonumber\\
	&&\quad
	+KN_rN_tH(N_c+H)
	\Bigr).
	\label{eq:draftComplexity}
\end{IEEEeqnarray}
The four terms correspond to carrier-domain attention, query deformation and field rendering, virtual-beam aggregation and antenna-domain unfolding, and residual refinement, respectively.
The main efficiency advantage of DRAFT is that its dense field rendering does not directly carry the full array-size factor $N_rN_t$.
Consequently, the point-wise rendering complexity scales with $KN_aN_s$, rather than $KN_aN_sN_rN_t$ under direct antenna-wise field rendering, avoiding repeated MIMO computation at every virtual radiator.

In addition, Table~\ref{exp03_complexity} provides a quantitative complexity comparison in terms of full-pipeline floating-point operations (FLOPs), inference latency, parameter counts, and CSI prediction accuracy.
For DRAFT, the active parameter count corresponds to a single regional expert, whereas the stored count includes all regional experts.

\subsection{Ablation Study}

We evaluate the following independently trained variants, where ``w/o'' denotes removal or replacement of the specified component:
\begin{itemize}
	\item \textbf{w/o RE (regional experts):} Replaces the four compact regional experts with a single full-scale global model, corresponding to DRAFT (Global) evaluated in Fig.~\ref{exp02_training_efficiency}.
	\item \textbf{w/o SSE (spatial-spectral encoding):} Replaces spatial convolutions and cross-subcarrier attention with a carrier-wise MLP.
	\item \textbf{w/o QD (query deformation):} Directly broadcasts the base query to all ray samples without angular or radial deformation.
	\item \textbf{w/o SU (spatial unfolding):} Replaces virtual-beam aggregation and DFT-based unfolding with a linear projection while retaining the residual refiner.
	\item \textbf{w/o AR (antenna refinement):} Removes the residual refiner.
	\item \textbf{w/o UAL (uncertainty-aware learning):} Uses a single candidate without candidate fusion or disagreement assessment.
\end{itemize}

Fig.~\ref{exp03_ablation_main} presents the snapshot-level CPSNR and SGCS distributions.
Removing AR causes the largest degradation in both metrics, highlighting the importance of compensating for residual mismatch after spatial unfolding.
Removing SSE or SU also reduces accuracy, confirming the benefits of spatial-spectral encoding and structured antenna reconstruction.
The full model performs better than the global variant without RE, while removing QD produces a smaller CPSNR loss.
The variant without UAL retains similar prediction accuracy, indicating that uncertainty-aware learning primarily adds reliability assessment with little change in CSI fidelity.

\subsection{Evaluation of Uncertainty-Aware Learning}

\begin{figure}[t]
	\centering
	\includegraphics[width=0.45\textwidth]{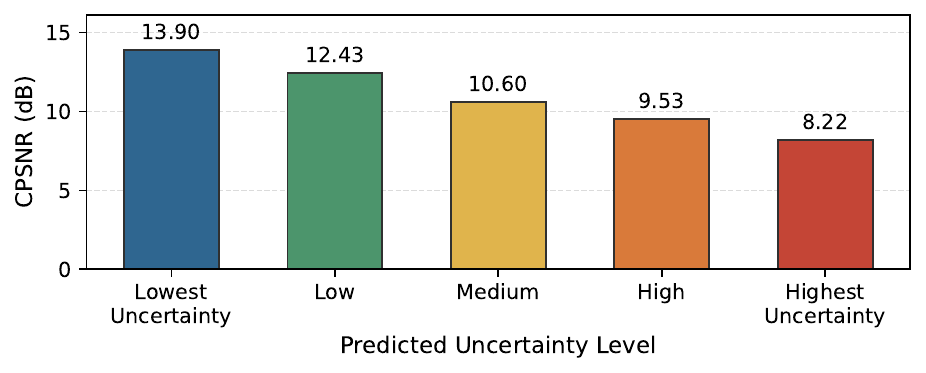}
	\captionsetup{font=footnotesize}
	\caption{The uncertainty identification performance.}
	\label{exp05_risk_bins}
\end{figure}

Fig.~\ref{exp05_risk_bins} evaluates the effectiveness of DRAFT's uncertainty assessment in identifying unreliable channel predictions.
We sort the test samples in ascending order of uncertainty score and divide them into five equally sized groups, each containing $20\%$ of the samples.
The mean CPSNR decreases monotonically from $13.90$ dB for the lowest-uncertainty group to $8.22$ dB for the highest-uncertainty group, yielding a $5.68$ dB separation.
This trend shows that candidate disagreement effectively distinguishes samples with different prediction difficulty.
Since the score requires no ground-truth downlink CSI, it provides a practical indicator of prediction risk during online inference.

\begin{figure}[t]
	\centering
	\includegraphics[width=0.45\textwidth]{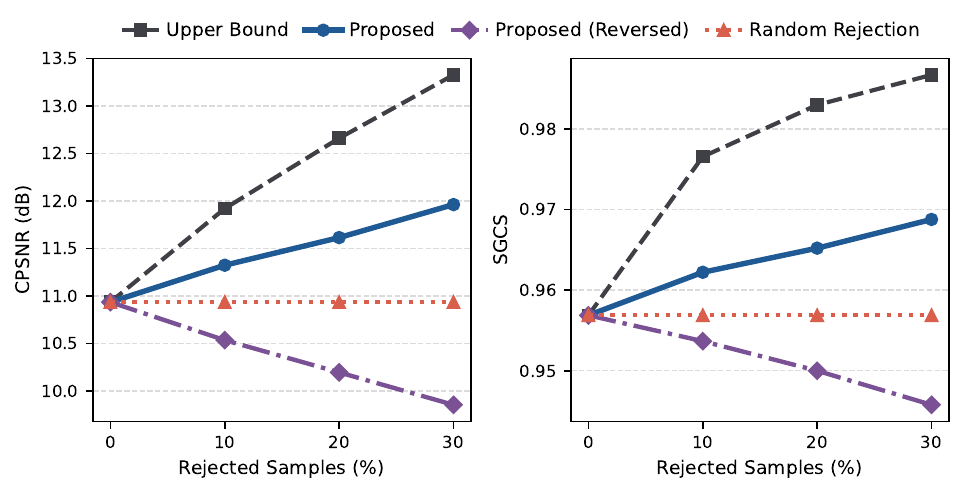}
	\captionsetup{font=footnotesize}
	\caption{The risk rejection performance.}
	\label{exp05_rejection}
\end{figure}

Fig.~\ref{exp05_rejection} further evaluates uncertainty-guided rejection for retaining reliable channel predictions.
The ``Proposed'' and ``Proposed (Reversed)'' curves reject samples with the highest and lowest uncertainty scores, respectively.
``Random Rejection'' reports the expected performance of the retained samples under random rejection, while the ``Upper Bound'' uses ground-truth CSI to reject the least accurate samples for each metric.
At a $30\%$ rejection rate, the proposed strategy increases the mean CPSNR from approximately $10.94$ to $11.96$ dB and improves SGCS from $0.957$ to $0.969$.
In contrast, reversed rejection degrades both metrics.
These results demonstrate that the proposed uncertainty score effectively identifies unreliable outputs and enables selective retention of more accurate CSI predictions.

\subsection{Evaluation over Real-World Datasets}

\begin{table}[t]
	\centering
	\caption{CSI prediction accuracy over the real-world dataset}
	\label{tab:realworld_performance}
	\scriptsize
	\renewcommand{\arraystretch}{1.15}
	\setlength{\tabcolsep}{2pt}
	\begin{tabular*}{\columnwidth}{@{\extracolsep{\fill}}lcccccc@{}}
		\toprule
		\multirow{3}{*}{\textbf{Method}}
		& \multicolumn{3}{c}{\textbf{CPSNR (dB) $\uparrow$}}
		& \multicolumn{3}{c}{\textbf{SGCS} $\uparrow$} \\
		\cmidrule(lr){2-4}\cmidrule(lr){5-7}
		& \makecell{Lower\\quartile} & Median & \makecell{Upper\\quartile}
		& \makecell{Lower\\quartile} & Median & \makecell{Upper\\quartile} \\
		\midrule
		DRAFT & $\mathbf{6.68}$ & $\mathbf{10.56}$ & $\mathbf{12.20}$
		& $\mathbf{0.9496}$ & $\mathbf{0.9771}$ & $\mathbf{0.9851}$ \\
		F$^4$-CKM-Lite & $4.98$ & $7.05$ & $8.20$
		& $0.9190$ & $0.9521$ & $0.9612$ \\
		WRF-GS+ & $2.98$ & $4.19$ & $5.68$
		& $0.8492$ & $0.9126$ & $0.9377$ \\
		NeRF$^2$ & $2.56$ & $3.90$ & $5.30$
		& $0.8219$ & $0.9038$ & $0.9321$ \\
		\bottomrule
	\end{tabular*}
\end{table}

\begin{figure}[t]
	\centering
	\includegraphics[width=0.45\textwidth]
	{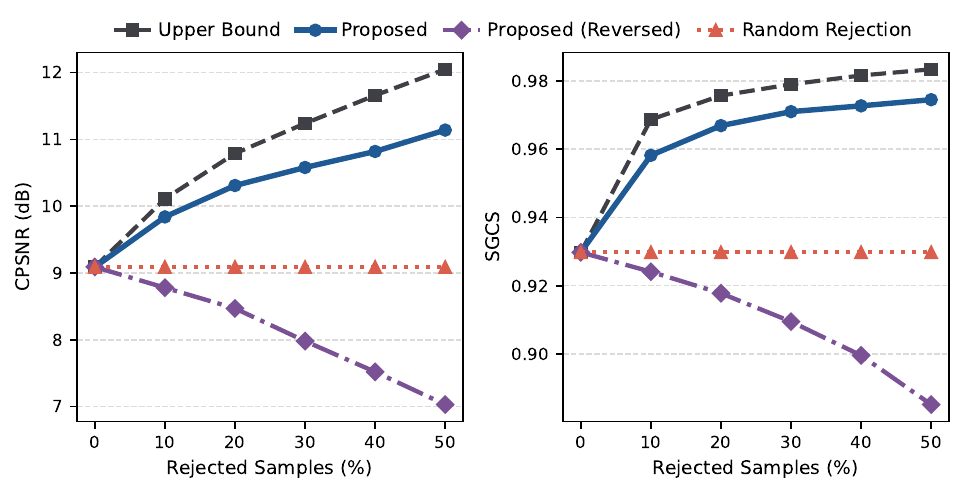}
	\captionsetup{font=footnotesize}
	\caption{The risk rejection performance over the real-world dataset.}
	\label{exp07_rejection}
\end{figure}

\begin{figure*}[t]
	\centering
	\includegraphics[width=0.85\linewidth]{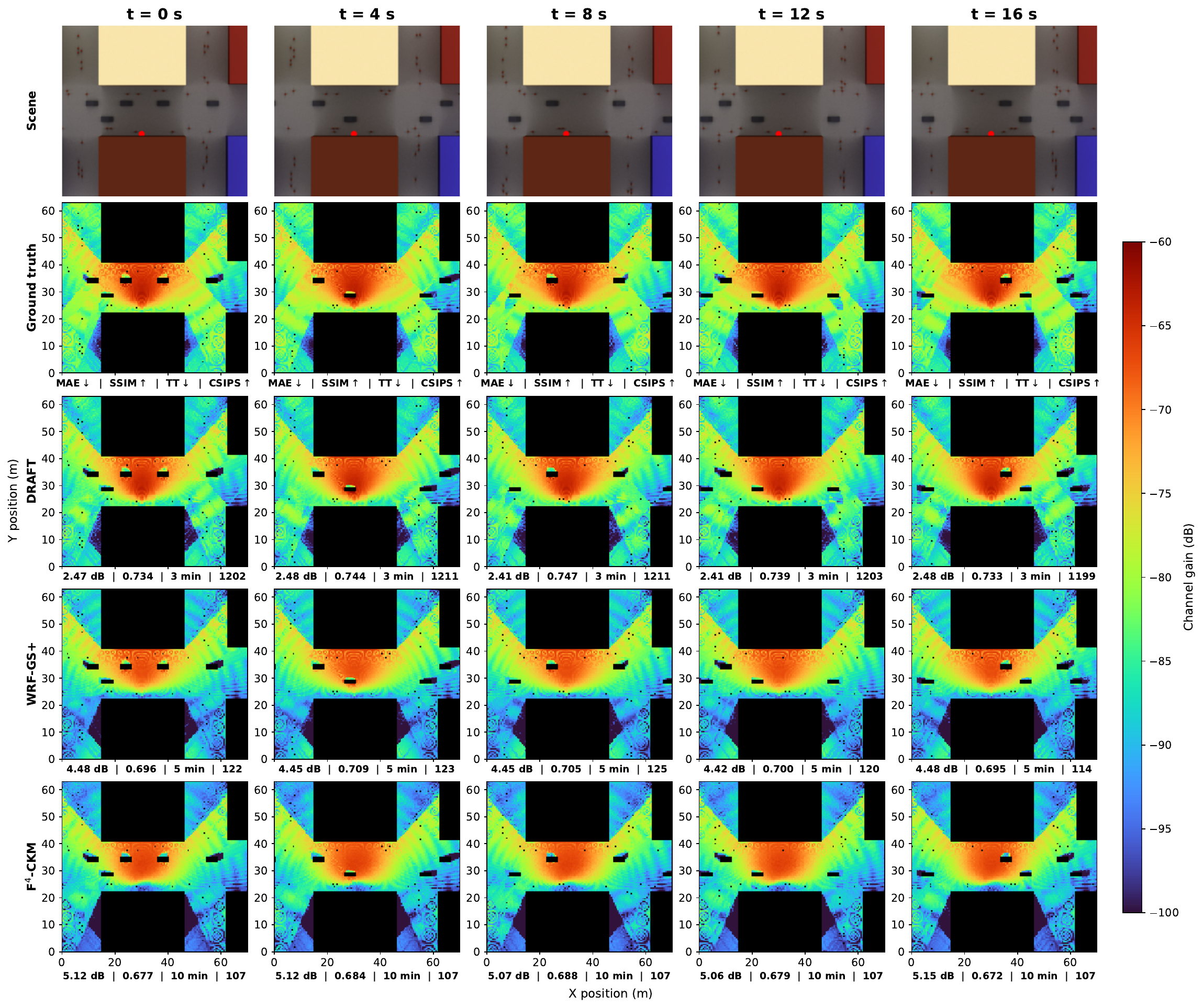}
	\captionsetup{font=footnotesize}
	\caption{Visualization of the learned dynamic CKM at a UE height of $0.9$ m with a grid spacing of $0.5$ m. The reported metrics are mean absolute error (MAE) of channel gain, structural similarity index (SSIM) \cite{Zhou2004image}, accumulated training time (TT), and complete CSI predictions per second (CSIPS).}
	\label{exp06_channel_gain_ep19}
\end{figure*}

Table~\ref{tab:realworld_performance} compares CSI prediction accuracy on the measured dataset.
It reports the lower quartile, median, and upper quartile of each metric over the $799$ test snapshots pooled from both measurement runs.
To accommodate the substantially larger measured antenna array within GPU memory, we adopt the F$^4$-CKM-Lite variant provided in \cite{Zhou2026f4}.
DRAFT achieves a median CPSNR of $10.56$ dB and a median SGCS of $0.9771$, compared with $7.05$ dB and $0.9521$ for F$^4$-CKM-Lite, the strongest baseline.
Its lower and upper quartiles also exceed those of all baselines for both metrics, demonstrating consistent gains across the measured data.

Fig.~\ref{exp07_rejection} further evaluates uncertainty-guided rejection on the measured channels using the same four strategies as in Fig.~\ref{exp05_rejection}.
At a $20\%$ rejection rate, the retained mean CPSNR increases from approximately $9.09$ to $10.31$ dB, while the mean SGCS improves from $0.930$ to $0.967$.
These results show that candidate disagreement remains an effective indicator for selecting reliable CSI predictions under measured channel conditions.

\subsection{Visualization of Dynamic CKM}

Fig.~\ref{exp06_channel_gain_ep19} compares the channel-gain maps at five time instants.
DRAFT captures the changing propagation patterns, notably the shadow behind a passing vehicle at $t=12$ s, whereas the baseline maps remain largely similar across time.
With only $3$ min of training, DRAFT achieves an MAE of $2.41$-$2.48$ dB and an SSIM of $0.733$-$0.747$.
In comparison, WRF-GS+ trained for $5$ min yields an MAE of $4.42$-$4.48$ dB and SSIM values of $0.695$-$0.709$, while F$^4$-CKM trained for $10$ min yields an MAE above $5$ dB and SSIM values of $0.672$-$0.688$.
DRAFT thus reconstructs both channel-gain magnitudes and spatial structures more accurately with less training time.
It also achieves an inference throughput of about $1{,}200$ CSIPS, compared with roughly $120$ and $107$ CSIPS for WRF-GS+ and F$^4$-CKM, respectively.
These results demonstrate that DRAFT captures environmental dynamics with fast training and high inference throughput.

\section{Conclusion}\label{Conclusion}

In this paper, we proposed DRAFT for real-time CKM inference in dynamic wireless environments.
Specifically, the framework predicts full downlink MIMO-OFDM CSI from routinely acquired uplink CSI without downlink pilots or precise user locations.
To jointly model dynamic propagation and maintain low inference complexity, DrafterNet transforms the radiance field once per observation, while lightweight rendering, post-render MIMO spatial unfolding, and regional expert routing further reduce the computational cost.
We also developed a multi-hypothesis radiance-field framework whose candidate disagreement provides an online indicator of prediction reliability. Experiments on both simulated and measured channels demonstrate that DRAFT improves CSI prediction accuracy while enabling faster training and inference than the considered baselines.
The proposed uncertainty measure also effectively identifies less reliable predictions without requiring ground-truth downlink CSI.

While candidate disagreement provides a useful measure of relative prediction reliability, calibrating this score to the probability of satisfying a prescribed accuracy requirement remains an open problem.
One promising direction is to incorporate a small number of online downlink channel measurements as reference observations to calibrate this relationship under time-varying propagation conditions.

\bibliographystyle{IEEEtran}
\bibliography{IEEEabrv,Reference}

\end{document}